\documentclass[11pt, a4paper]{article}
\usepackage{graphicx}
\usepackage{fullpage}
\usepackage{amsmath}
\usepackage{amssymb}
\usepackage{amsthm}
\usepackage{thmtools}
\usepackage{mathtools}
\usepackage{xcolor}
\usepackage[hidelinks]{hyperref}
\usepackage[framemethod=tikz]{mdframed}
\usepackage[ruled]{algorithm2e}
\usepackage{cleveref}
\usepackage{enumerate}

\theoremstyle{plain} % Theorem, Lemma, Corollary, Proposition, Conjecture, Criterion, Assertion
\newtheorem{theorem}{Theorem}[]
\newtheorem{lemma}{Lemma}[section]
\newtheorem{corollary}{Corollary}[section]

\theoremstyle{definition} % Definition, Condition, Problem, Example, Exercise, Algorithm, Question, Axiom, Property, Assumption, Hypothesis
\newtheorem{definition}{Definition}[section]

\theoremstyle{remark} % Remark, Note, Notation, Claim, Summary, Acknowledgment, Case, Conclusion
\newtheorem{claim}{Claim}[section]
\newtheorem{observation}{Observation}[section]
\crefname{observation}{Observation}{observations}
\crefname{claim}{Claim}{claims}

\newcommand{\avstr}{\operatorname{avstr}}

\newcommand{\V}{\mathcal{V}}
\newcommand{\D}{\mathcal{D}}
\newcommand{\Q}{\mathcal{Q}}

\newcommand{\len}{\operatorname{len}}
\newcommand{\var}{\operatorname{var}}
\newcommand{\N}{\mathcal N}
\newcommand{\sur}{\mathrm{sur}}
\newcommand{\br}{\mathrm{br}}
\newcommand{\eps}{\varepsilon}

\newmdenv[
    backgroundcolor=gray!15,
    linecolor=black,
    linewidth=1pt,
    roundcorner=12pt,
    frametitle={},
    suppressfirstparskip=true,
    innertopmargin=10pt,
    innerbottommargin=10pt,
    innerleftmargin=10pt,
    innerrightmargin=10pt
]{graybox}

\title{Euclidean Spanners with Near-Optimal Average Stretch}
\author{
Krishnendu Bhowmick \\
\small Faculty of Mathematics\\
\small TU Chemnitz, Germany \\
\small\texttt{krish.combi@gmail.com}
\and
Lazar Milenković \\
\small INSAIT, Sofia University\\
\small``St. Kliment Ohridski'' \\
\small\texttt{milenkovic.lazar@gmail.com}
\and
Shay Solomon \\
\small Tel Aviv University \\
\small\texttt{solo.shay@gmail.com}
}
\date{}

\begin{document}

\maketitle
\begin{abstract}
Given a set $P \subset \mathbb{R}^d$ of $n$ points and a geometric graph $H$ on $P$, the \emph{stretch} of a pair of distinct points is the ratio of their distance in $H$ to their Euclidean distance. The \emph{average stretch} of $H$ is the arithmetic mean of these ratios over all $\binom{n}{2}$ pairs of distinct points in $P$.
Dujmovi\'c, Morin, and Smid \cite{DMS15} showed that one can achieve average stretch $1+\widetilde{O}(n^{-1/5})$ using $O(n)$ edges in $\mathbb{R}^2$. More generally, they proved an average stretch bound of $1+\widetilde{O}(n^{-1/(2d+1)})$ for a spanner with $O(n)$ edges in $\mathbb{R}^d$.
In addition, they showed a lower bound instance in $\mathbb{R}^2$ where any spanner with $\widetilde{O}(n)$ edges must have average stretch at least $1+\widetilde\Omega(1/\sqrt{n})$. The best average stretch achievable with $\widetilde{O}(n)$ edges remained open.

In this paper, we show that every point set in the Euclidean plane admits a spanner with  $\widetilde{O}(n)$ edges and average stretch $1+\widetilde{O}(1/\sqrt{n})$, matching the aforementioned lower bound up to polylogarithmic factors. More generally, we extend this tradeoff to arbitrary fixed dimension $d$ and arbitrary number of edges $m$, showing that the average stretch is $1+\widetilde{O}(m^{-1/(2d-2)})$ using $\tilde{O}(m)$ edges in $\mathbb{R}^d$. Finally, we extend the two-dimensional lower bound, showing that our upper bound is tight up to polylogarithmic factors in any dimension and for any number of edges. We also provide a near-linear time implementation of our construction. 
\end{abstract}

\section{Introduction}

The complete graph on $n$ points preserves all Euclidean distances
exactly, at a cost of $\binom{n}{2}$ edges. With fewer edges, some
pairs must be joined by paths through other points. This paper asks how
close to $1$ the \emph{average} ratio of graph distance to Euclidean distance
can be made with a given number of edges. Formally, let $P$ be a set of
$n\ge 2$ points in $\mathbb{R}^d$. A \emph{geometric graph} on $P$ is
a graph $H=(P,E)$ in which each edge $pq$ has weight $|pq|$, the
Euclidean distance between its endpoints. Writing $d_H(p,q)$ for the
shortest-path distance in $H$, we call $H$ a \emph{$t$-spanner} of $P$
if $d_H(p,q)\le t|pq|$ for every pair $p,q\in P$. The smallest such
$t$ is the \emph{worst-case stretch} of~$H$.

The study of Euclidean spanners dates back to 1986, when Chew~\cite{Che86}
showed that every set of $n$ points in the plane admits a $\sqrt{10}$-spanner
with $O(n)$ edges. Clarkson~\cite{Cla87} and Keil~\cite{Kei88} independently
showed that, for every $0<\eps<1$, $O(n/\eps)$ edges suffice to achieve
stretch $1+\eps$ in the plane. Clarkson also treated the three-dimensional
case. Ruppert and Seidel~\cite{RS91} extended this tradeoff to every fixed
dimension $d\ge 2$, obtaining $(1+\eps)$-spanners with $O(n/\eps^{d-1})$
edges. In the decades since these pioneering works, Euclidean spanners
have been studied extensively. Their applications include approximation
algorithms for the Euclidean traveling salesman problem~\cite{RS98},
geometric distance oracles~\cite{GLNS08}, and the design of sparse
communication networks~\cite{HP00}. The monograph of Narasimhan and
Smid~\cite{NS07} gives a detailed account of the subject.

Le and Solomon~\cite{LS25} showed that the size--stretch tradeoff
achieved by Ruppert and Seidel~\cite{RS91} is asymptotically optimal.
For every fixed $d\ge 2$ and $\eps=\Omega(n^{-1/(d-1)})$ with
$0<\eps<1$, there are $n$-point sets in $\mathbb{R}^d$ for which
every $(1+\eps)$-spanner requires $\Omega(n/\eps^{d-1})$ edges.
The basic example consists of $\Theta(\eps^{-(d-1)})$ well-spaced
points on the unit sphere in $\mathbb{R}^d$. In the plane, one can
take the $k=\Theta(1/\eps)$ vertices of a regular polygon. A constant
fraction of its chords must appear as edges, giving
$\Omega(k^2)=\Omega(k/\eps)$ edges. Equally spaced points on two
opposite sides of a square give the same bound. Taking sufficiently
separated copies gives the bound for general $n$. Thus, even in the
plane, a spanner with only $O(n)$ edges must incur worst-case stretch
at least $1+\Omega(1)$ on some point sets.

\,\\\noindent\textbf{Average stretch.}
How much smaller can the stretch be on average? The \emph{stretch of a
pair} of distinct points $p,q\in P$ is the ratio $d_H(p,q)/|pq|$.
The \emph{average stretch} of $H$ is the arithmetic mean of these
ratios over all $\binom{n}{2}$ unordered pairs of distinct points,
\begin{equation}\label{eq:average}
  \avstr(H)=\frac{1}{\binom{n}{2}}
  \sum_{\{p,q\}\in\binom{P}{2}}\frac{d_H(p,q)}{|pq|}.
\end{equation}
For \emph{well-distributed} planar point sets, Aldous and Kendall~\cite{AK08}
showed that, for every fixed $\eps>0$, there is a \emph{Steiner spanner}%
\footnote{A Steiner spanner may use additional vertices outside $P$.
Its stretch is measured over pairs in $P$.} with average stretch
$1+O_\eps((\log n)/n^{1/3})$ and total weight at most $(1+\eps)$ times
the weight of a minimum Steiner tree for~$P$. Roughly speaking, their well-distribution condition requires that only a small fraction
of all pairs are close together on the scale of the square containing
the points.

To our knowledge, the only previous work devoted to constructing
Euclidean spanners with low average stretch for general point sets is
that of Dujmovi\'c, Morin, and Smid~\cite{DMS15}. For every
fixed $d\ge 2$ and every $n$-point set in $\mathbb{R}^d$, they
constructed a spanner on the input points with $O(n)$ edges and
average stretch $1+O((\log n/n)^{1/(2d+1)})$. They also proved a
planar lower bound using points evenly spaced on two opposite sides of
a square. On this point set, every spanner with $m=o(n^2)$ edges has
average stretch at least $1+\Omega(m^{-1/2})$.

Even in the plane, these results left a polynomial gap between the
upper and lower bounds for spanners with $O(n)$ edges. The construction
guaranteed $\avstr(H)-1=O((\log n/n)^{1/5})$ on every point set,
whereas the lower bound obtained from the two-sided example was
$\Omega(n^{-1/2})$.
Embedding this example in $\mathbb{R}^d$ leaves the lower bound
unchanged. The upper bound decays more slowly with $n$ as $d$ grows,
since its exponent drops to $1/(2d+1)$. Up to logarithmic factors, the
gap therefore grows from $n^{3/10}$ in the plane to
$n^{(2d-1)/(4d+2)}$ in dimension~$d$.%\footnote{The notation $\widetilde O$ and $\widetilde\Omega$ suppresses polylogarithmic factors in~$n$.}

\begin{graybox}
\textbf{Question 1.} For fixed $d\ge 2$, how close to $1$ can the average stretch be made on every $n$-point set in $\mathbb{R}^d$ using $\widetilde O(n)$ edges? More generally, how does the best attainable average stretch depend on the number $m$ of edges?
\end{graybox}

\,\\\noindent\textbf{Our results.}
In the plane, we {\bf close the gap up to polylogarithmic factors}. Every
$n$-point set admits a spanner with $\widetilde O(n)$ edges and average
stretch $1+\widetilde O(n^{-1/2})$, matching the exponent in the
lower bound of Dujmovi\'c, Morin, and Smid~\cite{DMS15}. More generally, for every fixed $d\ge 2$ and $n\le m=o(n^2)$, our
construction with $\widetilde O(m)$ edges matches, up to polylogarithmic
factors in $\avstr(H)-1$, our lower bound for spanners with $m$ edges.
Moreover, we can construct this spanner in near-linear time.

\begin{theorem}\label{thm:main}
For every fixed $d\ge 2$, every set of $n\ge 2$ points in $\mathbb{R}^d$
admits a spanner with $\widetilde O(n)$ edges and average stretch at
most $1+\widetilde O(n^{-1/(2d-2)})$. More generally, for every
integer $m$ with $n\le m\le\binom{n}{2}$, the point set admits a spanner
with $\widetilde O(m)$ edges and average stretch at most
$1+\widetilde O(m^{-1/(2d-2)})$. Moreover, the construction
time is $\widetilde{O}_d\!\left(m\right)$.
\end{theorem}

We generalize the planar lower-bound construction of Dujmovi\'c, Morin,
and Smid~\cite{DMS15} by replacing the equally spaced points on two
opposite sides of a square with two parallel $(d-1)$-dimensional grids.
The resulting lower bound matches the dependence on $m$ in
\Cref{thm:main} up to polylogarithmic factors whenever $m=o(n^2)$.

\begin{restatable}{theorem}{lb}\label{thm:lb}
For every fixed $d\ge 2$, there are $n$-point sets in $\mathbb{R}^d$
for arbitrarily large $n$ on which every spanner with $m=o(n^2)$ edges
has average stretch at least $1+\widetilde \Omega(m^{-1/(2(d-1))})$.
\end{restatable}

A pair with one point in each grid can have stretch close to $1$ only
if some crossing edge has its two endpoints close to the corresponding
points of the pair. The bound follows by counting how many such pairs
each crossing edge can serve.

Our results reveal a \textbf{separation between size and lightness}
when worst-case stretch is replaced by average stretch; the \emph{lightness} is the ratio of the total
edge weight to the weight of a Euclidean minimum spanning tree. In every fixed
dimension $d\ge 2$, averaging can reduce the number of edges needed
for a given stretch by a polynomial factor. In the plane, for example,
$\widetilde O(n)$ edges suffice for average stretch at most $1+\widetilde O(1/\sqrt n)$,
whereas guaranteeing the same stretch for every pair can require
$\widetilde \Omega(n^{3/2})$ edges~\cite{LS25}, a factor of
$\widetilde\Omega(\sqrt n)$ more. For lightness,
the planar lower bound of Le and Solomon~\cite{LS25} for worst-case
stretch already holds for average stretch. 
Indeed, scale the two-sided square example to have unit side length.
Its minimum spanning tree has weight $O(1)$, and every edge joining
opposite sides has weight at least $1$. Average stretch at most
$1+\eps$ forces $\Omega(\min\{n^2,\eps^{-2}\})$ such crossing edges,
giving the same lower bound on lightness.
(For $1/n\le\eps\le 1/2$,
the known lightness upper bound for worst-case stretch $1+\eps$ is
$O(\eps^{-2}\log(1/\eps))$~\cite{LS25}, within a logarithmic factor
of this lower bound.)

\,\\\noindent\textbf{Organization.}
\Cref{sec:warmup} introduces the construction on the square grid and
explains how to adapt it to arbitrary planar point sets.
\Cref{sec:lem,sec:constr} give the local geometric construction and
show how to combine the local graphs into a spanner for an arbitrary point set
in the plane.
\Cref{sec:highd,sec:lb} extend the construction to higher dimensions
and prove the lower bound, respectively. \Cref{sec:budget} gives the
tradeoff for larger spanner sizes, \Cref{sec:time} analyzes construction
time, and \Cref{sec:light} proves the lightness lower bound.

\section{Warm-up construction and technical highlights}\label{sec:warmup}
In \Cref{sec:basic}, we present a warm-up construction on a grid that serves as a guide for the full construction. Then, in \Cref{sec:general} we show how the basic construction extends to the general one.

\subsection{Simple construction}\label{sec:basic}
Consider the grid $G=\{1,\ldots,b\}^2$ of $n=b^2$ points. For simplicity, assume that $b=2^\ell+1$,
so the bounding square has side length $2^\ell$. We construct
a spanner $H$ with $O(n\log n)$ edges and average stretch
$1+O(\log n/\sqrt n)$.  In each square,
add a clique on its boundary grid points. If the square has unit side
length, stop; otherwise subdivide it along its horizontal and vertical
midlines and recurse on the four resulting squares. Adjacent squares share all the grid points on their common side.

\begin{figure}[htbp]
  \centering
  \begin{minipage}[t]{.48\linewidth}
    \vspace{0pt}\noindent
    \resizebox{\linewidth}{!}{\begin{tikzpicture}[
  x=4.8mm, y=4.8mm,
  boundary/.style={draw=black!80, line width=0.7pt},
  unit square/.style={draw=teal!75!black, fill=teal!23, line width=0.9pt}
]
  % The 17 lattice points on each side span 16 unit intervals.
  \draw[boundary] (1,1) rectangle (17,17);

  % Each triple gives the center and half-side of a square to subdivide.
  % Starting at the root, continue in its NE child, then NE, then SW.
  \foreach \cx/\cy/\halfside in {9/9/8, 13/13/4, 15/15/2, 14/14/1} {
    \begin{scope}[shift={(\cx,\cy)}]
      \draw[boundary] (-\halfside,0) -- (\halfside,0);
      \draw[boundary] (0,-\halfside) -- (0,\halfside);
    \end{scope}
  }

  % Mark the NE child of the final split. Its side length is one.
  \filldraw[unit square] (14,14) rectangle (15,15);

  % Draw the points last so the shared boundaries also show their vertices.
  \foreach \x in {1,...,17} {
    \foreach \y in {1,...,17} {
      \fill[black!75] (\x,\y) circle[radius=0.85pt];
    }
  }
\end{tikzpicture}\unskip}
  \end{minipage}\hfill
  \begin{minipage}[t]{.48\linewidth}
    \vspace{0pt}\noindent
    \resizebox{\linewidth}{!}{\begin{tikzpicture}[
  x=4.8mm, y=4.8mm,
  boundary/.style={draw=black!80, line width=0.7pt},
  direct/.style={draw=blue!75!black, line width=0.8pt,
                 dash pattern=on 2.3pt off 1.3pt},
  route/.style={draw=red!75!black, line width=1.25pt,
                line join=round, line cap=round},
  waypoint/.style={fill=red!75!black, draw=white, line width=0.3pt}
]
  % Each triple is the center and half-side of a square to subdivide.
  \draw[boundary] (1,1) rectangle (17,17);
  \foreach \cx/\cy/\halfside in {
    9/9/8,                          % root
    13/13/4, 15/15/2, 14/14/1,      % upper-right branch
    5/5/4,   7/3/2,   8/2/1         % lower-left branch
  } {
    \begin{scope}[shift={(\cx,\cy)}]
      \draw[boundary] (-\halfside,0) -- (\halfside,0);
      \draw[boundary] (0,-\halfside) -- (0,\halfside);
    \end{scope}
  }

  \foreach \x in {1,...,17} {
    \foreach \y in {1,...,17} {
      \fill[black!75] (\x,\y) circle[radius=0.85pt];
    }
  }

  \coordinate (p) at (8,2);
  \coordinate (q) at (14,14);

  % The segment crosses the boundaries at (8.5,3), (9,4), (11.5,9),
  % (13,12), and (13.5,13). Round to the nearest boundary lattice
  % point, choosing the larger x-coordinate in each tie.
  \foreach \name/\x/\y in {a/9/3,b/9/4,c/12/9,d/13/12,e/14/13} {
    \coordinate (\name) at (\x,\y);
  }

  \draw[route] (p) -- (a) -- (b) -- (c) -- (d) -- (e) -- (q);
  \draw[direct] (p) -- (q);

  \foreach \vertex in {a,b,c,d,e} {
    \filldraw[waypoint] (\vertex) circle[radius=1.45pt];
  }

  \foreach \vertex in {p,q} {
    \filldraw[fill=black, draw=white, line width=0.4pt]
      (\vertex) circle[radius=2pt];
  }

  \node[below left, inner sep=1.5pt, font=\small] at (p) {$p$};
  \node[above left, inner sep=1.5pt, font=\small] at (q) {$q$};

\end{tikzpicture}\unskip}
  \end{minipage}
  \caption{Recursive subdivision of the grid along one branch (left)
    and along the branches containing \(p\) and \(q\) (right).
    The solid red
    line shows the spanner path.}
  \label{fig:grid-spanner}
\end{figure}
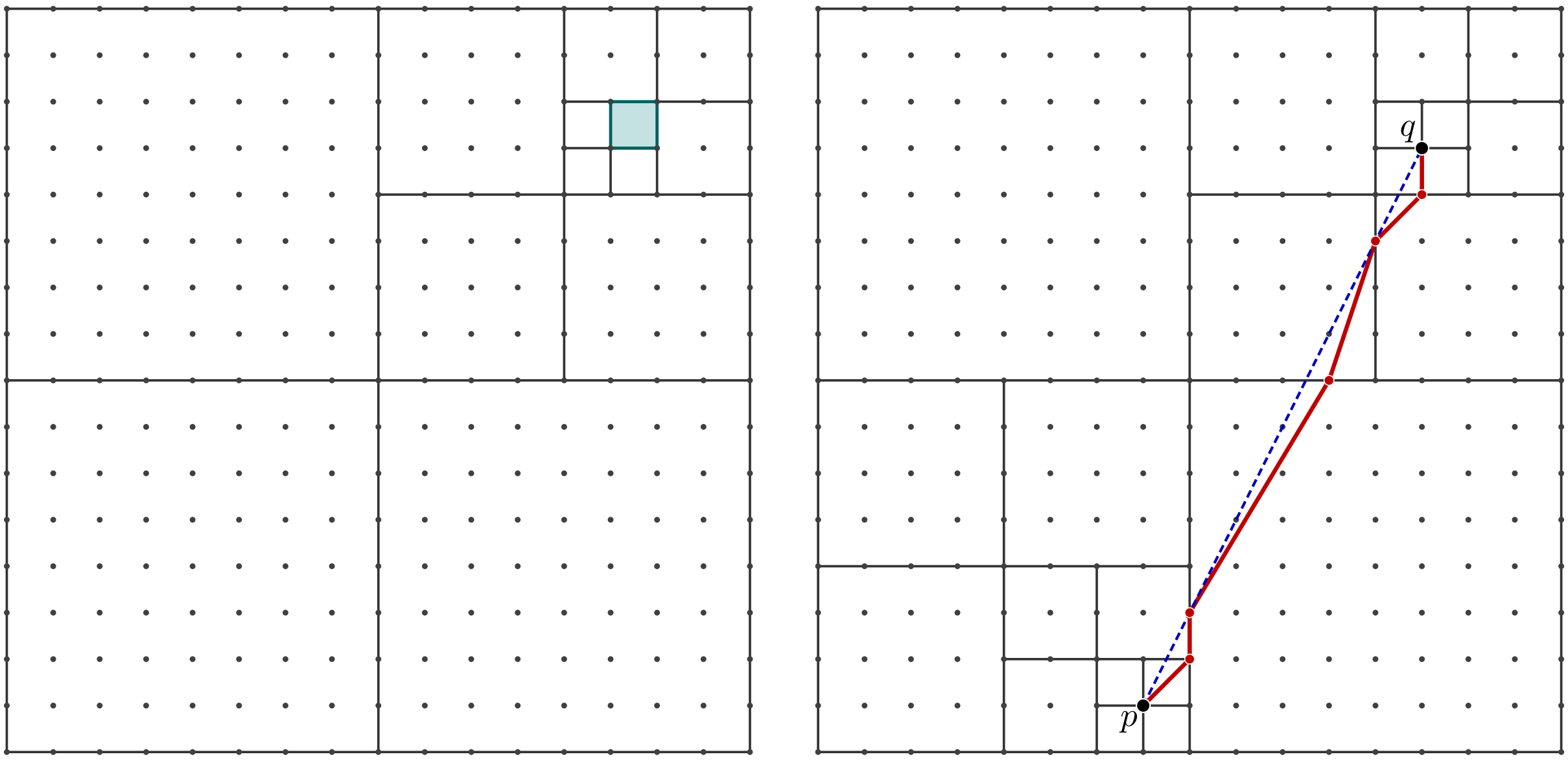

\,\\\noindent\textbf{Edge count.}
A square of side length $a$ has $4a$ boundary grid points, so its
boundary clique contributes $O(a^2)$ edges. The square contains
exactly $a^2$ unit squares, and each unit square belongs to just one
piece at a given level. Thus each level contributes $O(b^2)=O(n)$
edges, giving $O(n\log n)$ edges over all levels.

\,\\\noindent\textbf{Stretch for a pair of points.} We next analyze the length of a path joining two arbitrary points $p$ and $q$ in $G$. Consider the segment $pq$ and subdivide the grid $G$ (for the purpose of the analysis) into pieces as follows. Start with the original grid as a single piece. Whenever the interior of a piece contains $p$ or $q$, subdivide it according to the construction. 

We claim that there are $O(\log{n})$ pieces. To see why this holds, observe that at each recursion level, we split at most two pieces. Whenever we split a piece, the number of pieces increases by 3. Thus, the total number of pieces is at most $1+2\cdot 3\log{n} = O(\log{n})$.

Partition $pq$ into consecutive subsegments
$x_0x_1,\ldots,x_{k-1}x_k$, where $x_0=p$, $x_k=q$, and each
subsegment lies in one piece. Along a shared boundary, use the pieces
on one side. By convexity, each piece accounts for at most one
subsegment, so $k=O(\log n)$. Set $z_0=p$ and $z_k=q$. At each
intermediate crossing $x_i$, choose a nearest grid point $z_i$ on
the common boundary of the two consecutive pieces. Then
$|x_i z_i|\le 1/2$. Consecutive points $z_{i-1},z_i$ lie on the
boundary of the same piece and hence are joined by its clique whenever
they are distinct. Rounding $x_i$ can add at most $|x_i z_i|$ to
each of the two adjacent segments, so each crossing adds at most one
unit to the route length. Thus
\begin{align*}
\sum_{i=1}^k |z_{i-1}z_i| \le \sum_{i=1}^k |x_{i-1}x_i| + 2\sum_{i=1}^{k-1} |x_{i}z_i| \le |pq| + (k-1) \le |pq| + O(\log{n}).
\end{align*}

\,\\\noindent\textbf{Average stretch.}
For every pair $p,q$, the path above has length at most
$|pq|+C\log n$ for an absolute constant $C$. Averaging over the
$\binom n2$ unordered pairs gives
\[
  \avstr(H)
  \le \frac{1}{\binom n2}\sum_{\{p,q\}\subseteq G}
      \frac{|pq|+C\log n}{|pq|}
  = 1+\frac{C\log n}{\binom n2}
      \sum_{\{p,q\}\subseteq G}\frac{1}{|pq|}.
\]
To bound the last sum, fix $p$ and group the other points according
to $j=\|p-q\|_\infty$. The points in group $j$ lie on the boundary
of a square of side length $2j$ centered at $p$. There are at most
$8j$ such points, each at Euclidean distance at least $j$ from $p$,
so the group contributes at most $8$ to $\sum_{q\ne p}1/|pq|$.
There are at most $b-1$ groups. Summing over $p$ counts each unordered
pair twice, giving a total of $O(nb)=O(n\sqrt n)$. Substituting above
yields $\avstr(H)\le 1+O(\log n/\sqrt n)$.

%\shay{should explain why $\sum_{p \neq q} \frac{1}{|pq|}$ is $O(n \sqrt{n})$, this is a crucial part}

\subsection{General construction}\label{sec:general}

Two difficulties arise when we transition from the grid to an arbitrary
point set. First, the aspect ratio can be arbitrarily large, so the
depth of the subdivision need not be bounded in terms of $n$ alone.
In \Cref{sec:basic}, the $O(\log n)$ depth bound entered both analyses.
For the edge count, we added $O(n)$ edges per level. For the stretch,
we subdivided only the pieces containing $p$ or $q$ in their interior,
so each level introduced only $O(1)$ additional pieces. The segment
$pq$ therefore had only $O(\log n)$ crossings at which we incurred a
rounding error. Second, the grid supplied regularly spaced boundary
points, so each crossing could be rounded to a boundary vertex at
distance at most $1/2$. For an arbitrary point set, a cell boundary
may contain no input point at all.

\,\\\noindent\textbf{Quadtrees.}
By a lemma of Chan~\cite{Cha98}, three shifted quadtrees suffice to ensure
that every pair $p,q$ is contained in a cell of side length at most
$16|pq|$ in at least one of the trees (see \Cref{lem:shifting}). We apply
the same construction to each tree and take the union of their edges.
For the analysis, assign each pair to one such cell. In what follows
we describe the construction for a single tree. A cell of side length
$\Delta$ only needs to provide short paths for its assigned pairs,
all of which satisfy $|pq|\ge\Delta/16$.

Consider the heavy-light decomposition of the quadtree, where the
heavy child of an internal cell is a child containing the
largest number of points, with ties broken arbitrarily. For each quadtree cell, we choose its representative to be its unique point if the cell is a leaf and the representative of its heavy child otherwise. In each cell we add
\emph{star edges} joining its representative to every other point
in the cell. All cells along a heavy path share a representative,
so the star of each descendant on the path is contained in the star
of each of its ancestors on the path.

Let $P_v$ be the set of points in cell $v$. Starting at $v$, follow
heavy children for $L=\lceil\log_2(2n)\rceil$ levels, stopping early
if we reach a leaf. Let $N_v$ be the set of points in the cell reached
this way, and put $t_v=|P_v\setminus N_v|$. The choice of $N_v$ serves
two purposes. Its star edges can be reused at $v$, which helps bound
the edge count, and its points lie close to the representative of $v$,
which gives short paths through the star.

\begin{figure}[h]
    \centering
    \begin{tikzpicture}[
  x=4.8mm, y=4.8mm,
  boundary/.style={draw=black!80, line width=0.7pt},
  near square/.style={draw=teal!75!black, fill=teal!23, line width=0.9pt},
  spoke/.style={draw=black!65, line width=0pt}
]
  % Schematic of the star at v. The shaded square contains the representative.
  \draw[boundary] (1,1) rectangle (17,17);
  \foreach \cx/\cy/\halfside in {9/9/8, 13/13/4, 15/15/2, 14/14/1} {
    \begin{scope}[shift={(\cx,\cy)}]
      \draw[boundary] (-\halfside,0) -- (\halfside,0);
      \draw[boundary] (0,-\halfside) -- (0,\halfside);
    \end{scope}
  }
  \filldraw[near square] (14,14) rectangle (15,15);

  \coordinate (rv) at (14.24,14.23);
  % Five spoke endpoints are outside the shaded square and two are inside.
  \def\otherpoints{%
    2.84/12.16, 6.93/3.53, 13.70/3.80, 15.64/10.33,
    13.43/13.51, 14.25/14.68, 14.70/14.20}
  % A zero-width PDF stroke renders as a device hairline.
  \foreach \x/\y in \otherpoints {
    \draw[spoke] (rv) -- (\x,\y);
  }
  \foreach \x/\y in \otherpoints {
    \fill (\x,\y) circle[radius=1.55pt];
  }
  \filldraw[fill=red!78!orange, draw=white, line width=0.35pt]
    (rv) circle[radius=2.05pt];

  \node[left=3pt, inner sep=0pt] at (1,5) {$P_v$};
  \node[right=2pt, inner sep=0pt, text=teal!75!black] at (15,14.5) {$N_v$};
\end{tikzpicture}
    \caption{The outer square is the quadtree cell $v$, with point set
$P_v$. Starting at $v$ and following heavy children for
$L=\lceil\log_2(2n)\rceil$ levels (or until reaching a leaf) leads
to the shaded cell, with point set $N_v$. The red point is the common
representative of the two cells. Every star edge from this point to
another point of $N_v$ is reused in the star of $v$.}
    \label{fig:near-set}
\end{figure}
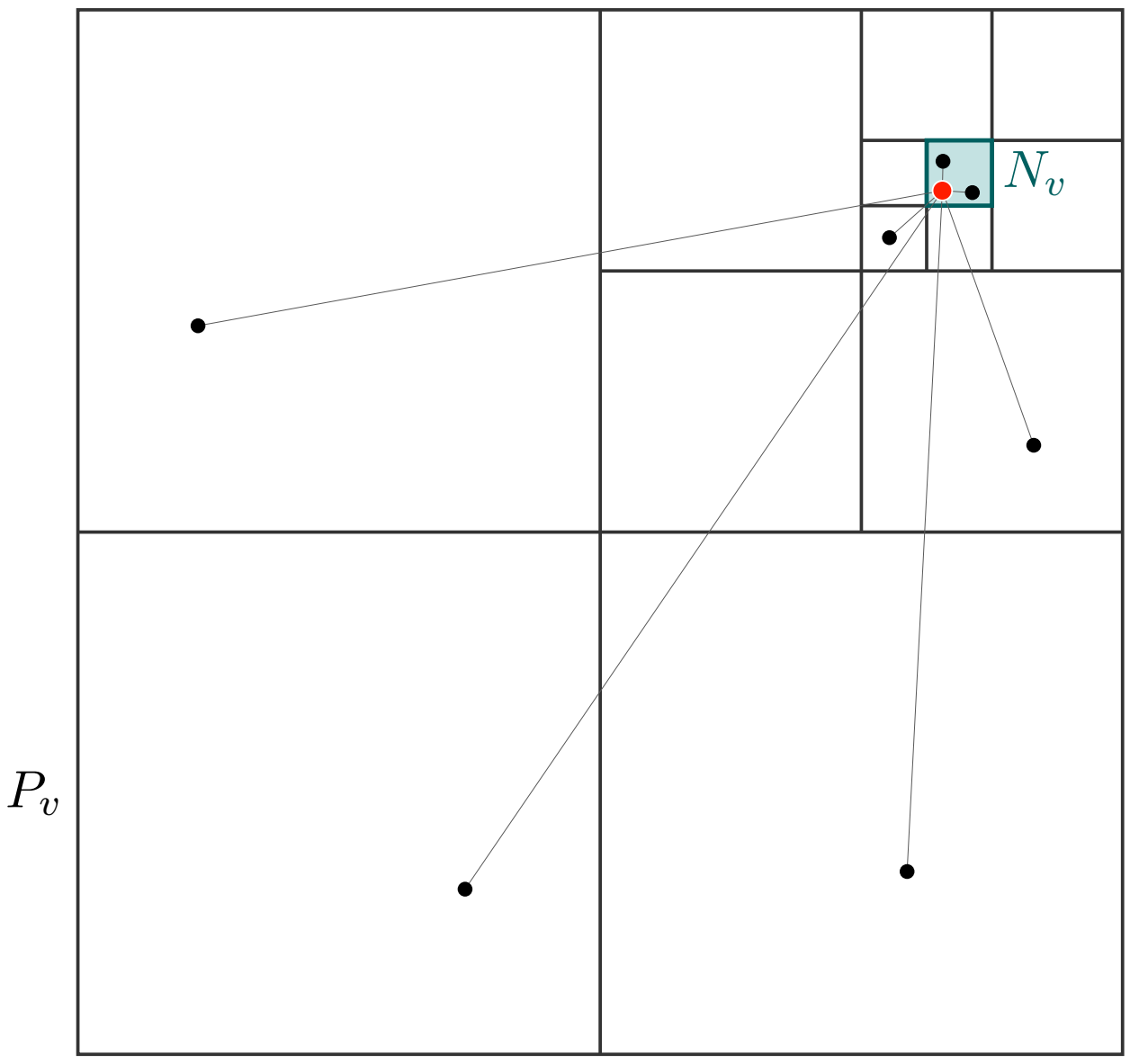

On the grid, we bounded the edge count by summing over the levels of
the subdivision. Here the tree may be arbitrarily deep, so we count
how often each point contributes a new edge. Consider adding the stars
from the leaves upward. When we process $v$, the star edges to $N_v$
are already present, so each new edge can be charged to a point in
$P_v\setminus N_v$. Thus $v$ contributes at most $t_v$ new star edges.
To bound this sum, fix a point $p$. If $p\in P_v\setminus N_v$, the
quadtree path from $v$ to the leaf containing $p$ takes a light edge within
its first $L$ steps. There are at most $\log_2 n$ light edges on the
root-to-$p$ path, since each such edge at least halves the number of
points. Each light edge can account for at most $L$ ancestors $v$.
Thus $p$ is counted $O(\log^2 n)$ times per tree. Summing over all
points and the three trees gives $\sum_v t_v=O(n\log^2 n)$.

We next analyze stretch of the construction. Consider a pair $p,q$ assigned to a cell $v$ of side length $\Delta$. Let $r_v$ be the representative of $v$ and observe that it belong to $N_v$.
If one endpoint, say $p$, belongs to $N_v$, then we claim that the path $\langle p, r_v, q\rangle$ has small stretch.  After $L$ subdivisions the cell containing $N_v$ has diameter
at most $\sqrt{2}\Delta/2^L\le\Delta/n$; if we reach a leaf earlier,
then $p=r_v$. Thus $|pr_v|\le\Delta/n$, and the route through $r_v$ has length
$
  |pr_v|+|r_vq|\le |pq|+2|pr_v|\le |pq|+2\Delta/n.
$
Since $|pq|\ge\Delta/16$, the stretch of this route is $1+O(1/n)$.

The remaining pairs assigned to $v$ have both endpoints in
$P_v\setminus N_v$. Below we construct $\widetilde O(t_v)$
\emph{local edges} that give each such pair $p,q$ a path of length
at most $(1+\widetilde O(1/\sqrt{t_v}))|pq|$. Summing over cells
and including the star edges gives $\widetilde O(n)$ edges overall.

To bound the average stretch, sum the excess above $1$ over all
unordered pairs. As we showed above, each pair handled by a star contributes $O(1/n)$ to the excess. The local edges handle at most $\binom{t_v}{2}$ pairs at $v$ and each pair contributes $\widetilde O(1/\sqrt{t_v})$ to the excess. Thus the total excess
stretch of such pairs is at most
$
  \sum_{v}\widetilde O(t_v^{3/2})
  \le \widetilde O(\sqrt n)\sum_v t_v
  = \widetilde O(n^{3/2}).
$
Dividing by $\binom n2$, and adding the $O(1/n)$ contribution of the
star-handled pairs to the average, gives average stretch
$1+\widetilde O(1/\sqrt n)$.

\,\\\noindent\textbf{Local spanner.}
It remains to show how to construct the local spanner, i.e., the spanner that handles pairs of points within a single square that are sufficiently far apart. We assume by scaling that the input point set is $X \subset [0,1]^2$ and let $t = |X|$. Set $\delta$ and $J$ so that $\delta = 2^{-J} = \Theta(1/\sqrt{t})$. We will show that the stretch between any two points at distance at least $1/16$ is $1+\widetilde{O}(\delta)=1+\widetilde{O}(1/\sqrt{t})$ and that the number of spanner edges is $\widetilde{O}(4^J) = \widetilde{O}(t)$.

\begin{figure}[h]
    \centering
    \begin{tikzpicture}[
  x=15.25mm, y=17mm,
  slope node/.style={
    draw=black!50, line width=0.35pt, rounded corners=1.2pt,
    minimum width=13.85mm, minimum height=9.4mm,
    inner xsep=1.1pt, inner ysep=2pt, align=center, font=\footnotesize
  },
  branch/.style={draw=black!65, line width=0.5pt}
]
  % Each entry gives k, t, and the two endpoints of I_(k,t).
  % At level k, nodes are ordered by t from left to right.
  \foreach \level/\idx/\lo/\hi in {
    0/0/-1/1,
    1/0/-1/0,          1/1/0/1,
    2/0/-1/-\frac12,   2/1/-\frac12/0,
    2/2/0/\frac12,     2/3/\frac12/1,
    3/0/-1/-\frac34,   3/1/-\frac34/-\frac12,
    3/2/-\frac12/-\frac14, 3/3/-\frac14/0,
    3/4/0/\frac14,     3/5/\frac14/\frac12,
    3/6/\frac12/\frac34,   3/7/\frac34/1
  } {
    % Center each parent over the block of leaves that it spans.
    \node[slope node] (slope-\level-\idx)
      at ({(\idx+0.5)*8/(2^\level)}, {-\level}) {
        {\scriptsize\color{teal!65!black}$(\level,\idx)$}\\[-0.4pt]
        $\left[\lo,\hi\right]$
      };
    \ifnum\level>0
      \pgfmathtruncatemacro{\parentlevel}{\level-1}
      \pgfmathtruncatemacro{\parentidx}{floor(\idx/2)}
      \draw[branch] (slope-\parentlevel-\parentidx.south)
                 -- (slope-\level-\idx.north);
    \fi
  }
\end{tikzpicture}
    \caption{Slope tree with node indices and corresponding intervals.}
    \label{fig:slope-tree}
\end{figure}
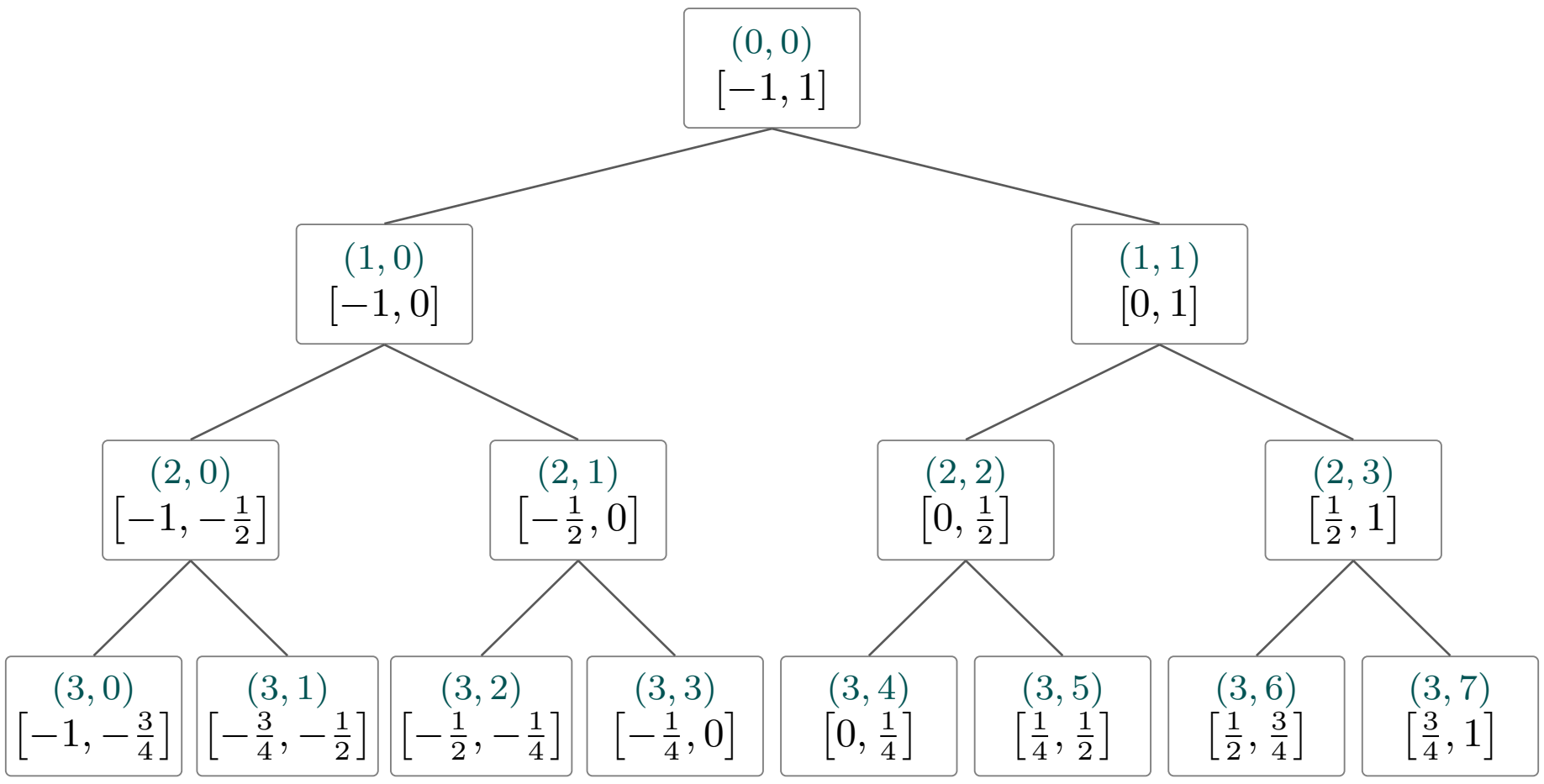

In the rest of this discussion we consider pairs of points $p$ and $q$ whose slope $\tau$ falls in $[-1,1]$. For the pairs whose slope is not in this range, we repeat the construction on the point set after mapping \((x,y)\) to \((1-y,x)\), and take the union of the resulting edge sets. 

We would like to construct a path that progresses monotonically from left to right while remaining close to the line through $p$ and $q$. The key observation is that the longer a step is, the more accurately its direction must approximate the direction of $pq$.

To follow this intuition, we introduce a \emph{slope tree}, which is a binary tree whose nodes correspond to subintervals of $[-1,1]$. In particular, the root $(0,0)$ corresponds to the interval $[-1,1]$, and its children $(1,0)$ and $(1,1)$ correspond to intervals $[-1,0]$ and $[0,1]$, respectively. In general, a node in this tree is indexed by $(k, i)$, where $k$ is the level in the tree such that $0 \le k \le J$. Every internal node $(k, i)$ has two children: $(k+1,2i)$ and $(k+1,2i+1)$ whose corresponding intervals are the two halves of the interval corresponding to $(k,i)$. Observe that the width of the interval at the $k$th level in the tree for $0 \le k \le J$ is $2^{1-k}$.

Our construction has $J+1$ levels, $0 \le k \le J$, each of which is guided by the slope tree. At the $k$th level of construction, divide the unit square into columns of width $\ell_k = 2^k\delta/64 = 2^{k-J}/64$. For a point $p$, its level-$k$ column index is the column it belongs to. The construction is as follows.
At level $0$, the root receives the whole point set $X$. Partition the points into columns of width $\ell_0=\Theta(2^{-J})$. 
For a point $p$ and slope $\tau \in [-1,1]$, define its \emph{intercept with slope $\tau$} as $f_\tau(p) = y(p) - \tau x(p)$.
Partition the points in each column into bins of width $\delta$ according to their intercept with slope $-1$. For each column and each bin in the column, let the \emph{left survivor} and \emph{right survivor} be the leftmost and the rightmost point (according to the $x$ coordinate) in the bin. Add an edge between every point in the bin and the left and right survivors. Call these edges \emph{survivor edges}.
At level $k$, for $1 \le k \le J$, each level-$k$ node of the slope tree receives the survivors from its parent node. Consider a node $(k,i)$ and let the corresponding interval be $[c,d]$. Partition the points (survivors from level $k-1$) into columns of width $\ell_k = \Theta(2^{k-J})$ and partition every column into bins of width $\delta$ according to the intercept with slope $c$. At any node of the slope tree, the set of points that lie in the same column and whose intercepts fall in the same bin is called a \emph{bucket}.
For each bucket, connect all the points with the left survivor and the right survivor. This concludes the description of the spanner for levels $0 \le k \le J$. Finally, consider a survivor $p$ at level $J$. Call such a point a \emph{leaf survivor}. For each leaf \(w\) with slope interval \([c,d]\), let \(S_w\) be its set of survivors. Add an edge between every pair \(p,q\in S_w\) satisfying
$
c_J(p)<c_J(q)$
and 
$|f_c(p)-f_c(q)|\leq6(J+1)\delta.
$
We call these edges bridges.

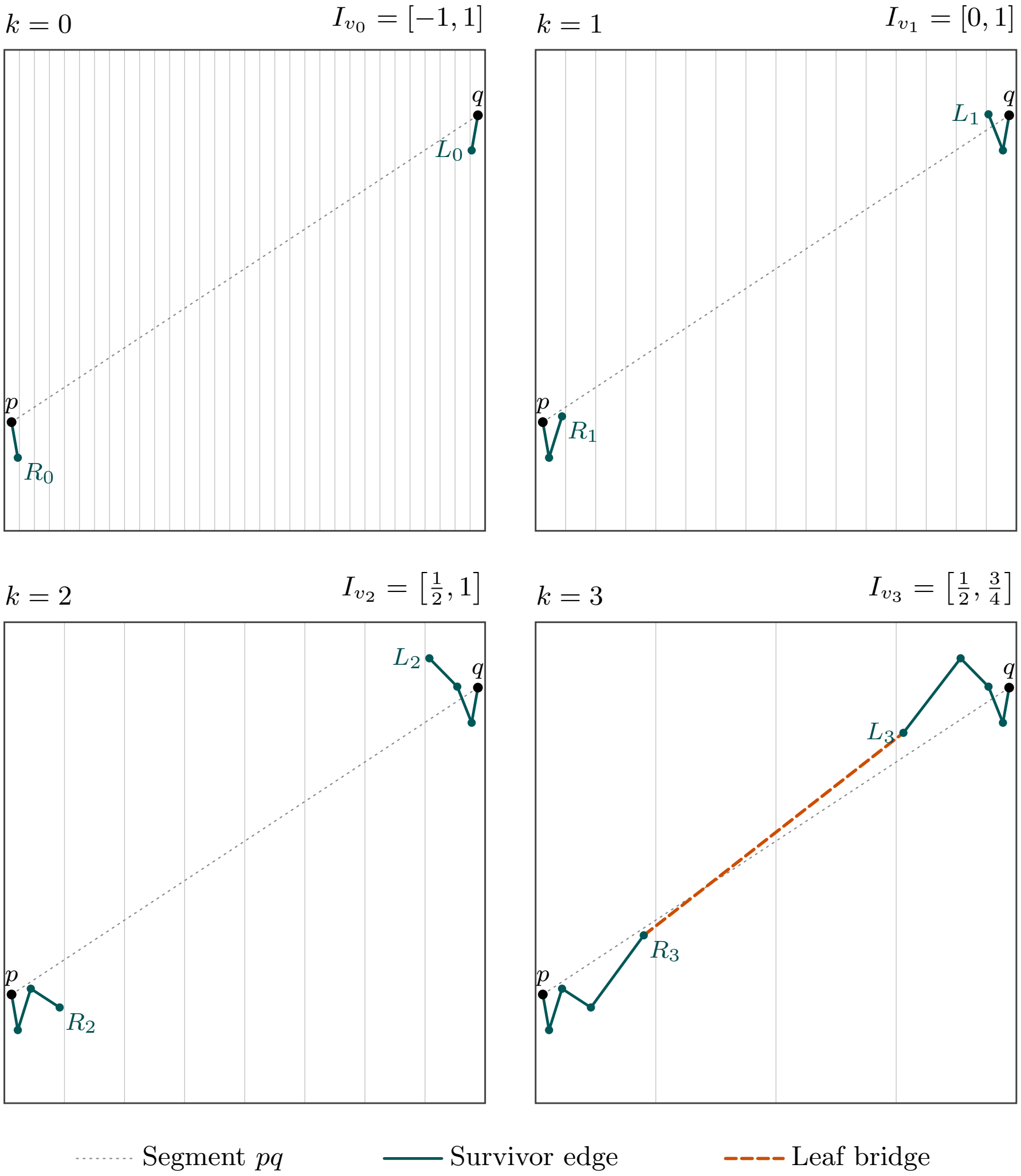
\begin{figure}
    \centering
    % Include with \input{slope-tree-path.tex} in a document that loads TikZ.
% The four panels show the same unit square. For this illustration the
% final column width is 1/4, and the intercept-bin width is delta = 1/8.
\begin{tikzpicture}[
  x=5.55cm, y=5.55cm,
  column line/.style={draw=black!24, line width=0.25pt},
  frame/.style={draw=black!75, line width=0.55pt},
  reference segment/.style={draw=black!47, line width=0.4pt,
                            dash pattern=on 0.6pt off 1.6pt, line cap=round},
  survivor edge/.style={draw=teal!68!black, line width=0.9pt,
                        line cap=round, line join=round},
  leaf bridge/.style={draw=orange!75!red!80!black, line width=1.05pt,
                      dash pattern=on 3.5pt off 1.8pt, line cap=round},
  survivor point/.style={fill=teal!68!black},
  point label/.style={font=\scriptsize, inner sep=0.7pt},
  panel label/.style={font=\footnotesize, inner sep=0pt}
]
  % p and q have slope 319/485. The corresponding nodes are
  % (0,0), (1,1), (2,3), (3,6).
  % Entries below give k, the column count, the panel offset, and I_v.
  \foreach \k/\cols/\ox/\oy/\lo/\hi in {
    0/32/0/1.19/-1/1,       1/16/1.105/1.19/0/1,
    2/8/0/0/\frac12/1,      3/4/1.105/0/\frac12/\frac34
  }{
    \begin{scope}[shift={(\ox,\oy)}, name prefix=panel-\k-]
      \coordinate (r-start) at (.015,.226); % p
      \coordinate (l-start) at (.985,.864); % q
      % Right survivors from p and left survivors from q, by level.
      \foreach \i/\rx/\ry/\lx/\ly in {
        0/.028/.152/.972/.791, 1/.055/.238/.942/.866,
        2/.115/.199/.884/.925, 3/.225/.349/.765/.770
      }{
        \coordinate (r-\i) at (\rx,\ry);
        \coordinate (l-\i) at (\lx,\ly);
      }

      \node[panel label, anchor=south west] at (0,1.035)
        {$k=\k$};
      \node[panel label, anchor=south east] at (1,1.035)
        {$I_{v_{\k}}=\left[\lo,\hi\right]$};
      \pgfmathtruncatemacro{\lastline}{\cols-1}
      \foreach \j in {1,...,\lastline}
        \draw[column line] ({\j/\cols},0) -- ({\j/\cols},1);
      \draw[frame] (0,0) rectangle (1,1);
      \draw[reference segment] (r-start) -- (l-start);

      % Both chains accumulate. Their first connecting edge is the leaf bridge.
      \foreach \i/\prev in {0/start,1/0,2/1,3/2}{
        \ifnum\i>\k\relax\else
          \draw[survivor edge] (r-\prev) -- (r-\i);
          \draw[survivor edge] (l-\prev) -- (l-\i);
        \fi
      }
      \ifnum\k=3\relax
        \draw[leaf bridge] (r-3) -- (l-3);
      \fi

      \foreach \i in {0,...,\k}{
        \fill[survivor point] (r-\i) circle[radius=1.35pt];
        \fill[survivor point] (l-\i) circle[radius=1.35pt];
      }
      \fill (r-start) circle[radius=1.6pt]
        node[point label, above=2pt] {$p$};
      \fill (l-start) circle[radius=1.6pt]
        node[point label, above=2pt] {$q$};
      \node[point label, below right=0.9pt, text=teal!60!black] at (r-\k) {$R_{\k}$};
      \node[point label, left=1.4pt, text=teal!60!black] at (l-\k) {$L_{\k}$};
    \end{scope}
  }

  \draw[reference segment] (.15,-.115) -- (.27,-.115);
  \node[anchor=west, font=\footnotesize, inner sep=2.5pt] at (.27,-.115)
    {Segment $pq$};
  \draw[survivor edge] (.79,-.115) -- (.91,-.115);
  \node[anchor=west, font=\footnotesize, inner sep=2.5pt] at (.91,-.115)
    {Survivor edge};
  \draw[leaf bridge] (1.50,-.115) -- (1.62,-.115);
  \node[anchor=west, font=\footnotesize, inner sep=2.5pt] at (1.62,-.115)
    {Leaf bridge};
\end{tikzpicture}
    \caption{The local path for a pair $p,q$, shown level by level. Between two consecutive levels, the slope interval halves
and the column width doubles. The path follows right survivors from $p$ and left survivors from $q$; the dashed bridge joins the two
sequences at the final level. (The illustration shows an enlarged square window of side \(1/16\).) }
    \label{fig:local-path}
\end{figure}
We first show that the number of survivor edges is
$\widetilde{O}(4^J)=\widetilde{O}(t)$. To see this, observe that
at any level $k$, there are $2^k$ nodes, $O(2^{J-k})$ columns per
node, and $O(2^J)$ bins per column, giving $O(4^J)$ buckets in
total. Each nonempty bucket at an internal node passes its left
and right survivors to both children of that node. Thus, at each
level $k \geq 1$, there are $O(4^J)$ incoming point occurrences,
where a point received by multiple nodes is counted once for each
such node. Each occurrence contributes at most two survivor edges.
Accounting also for the $O(t)$ survivor edges at the root, we
obtain a total of $O(t+J4^J)=\widetilde{O}(t)$ survivor edges.

Fix a leaf survivor $p$. There are at most 65 level-$J$ columns, since $\ell_J = 1/64$. For each of the columns on the right of $p$, there are $\widetilde{O}(1)$ leaf survivors satisfying the bridge condition \emph(ii). Thus, each leaf survivor occurrence contributes $\widetilde{O}(1)$ bridges. We proceed to bound the number of leaf survivors. By definition there are $2^J$ leaf nodes, $O(1)$ columns per leaf and $\Theta(1/\delta)=\Theta(2^J)$ bins per column per leaf at level $J$. Each bucket has at most 2 survivors. In particular, the number of leaf survivors is $O(4^J) = O(t)$. Putting everything together, the spanner contains $\widetilde{O}(t)$ edges.

We finally bound the length of spanner paths. Fix a pair $p, q \in X$ with $|pq| \ge 1/16$, and assume that $x(p) < x(q)$. Let $\tau$ be the slope of the segment $pq$. Starting from the root traverse a path in the tree consisting of nodes whose interval contains $\tau$. Let this sequence be $v_0, \ldots v_J$. For $0 \le k \le J$, let $z_k$ be the right survivor in the bucket containing \(z_{k-1}\) at node \(v_k\), starting with \(z_{-1}=p\).

Let $z_J$ be the leaf survivor at the end of this sequence. Using the properties of the intercept, one can show that $|f_\tau(z_k) - f_\tau(z_{k-1})|$ is upper bounded (asymptotically) by the product of column width, which is $\Theta(2^{k-J})$ and the width of the interval, which is $\Theta(2^{-k})$ plus an additive term of $\delta$ which comes from the bin width. Hence, $|f_\tau(z_k) - f_\tau(z_{k-1})|$ is upper bounded by $O(2^{-J})$. Using the preceding fact, we can also upper bound $|f_\tau(p) - f_\tau(z_J)|$ by $\widetilde O((J+1)2^{-J}) = \widetilde{O}(\delta)$. Let $a= z_J$ be the leaf survivor in the sequence and define an analogous sequence from $q$, following the left survivor instead. Let $b$ be the corresponding leaf survivor. We have $|f_\tau(p) - f_\tau(a)| = \widetilde{O}(\delta)$ and $|f_\tau(q) - f_\tau(b)| = \widetilde{O}(\delta)$. In particular, $|f_\tau(a) - f_\tau(b)| = \widetilde{O}(\delta)$, and more concretely one can show that there is a bridge between $a$ and $b$. This describes the spanner path, which makes an additive error $\widetilde O(\delta)$ at every step, yielding the total stretch $1+\widetilde{O}(\delta) = 1+\widetilde{O}(1/\sqrt{t})$, as required.
\section{Main lemma}\label{sec:lem}

This section is dedicated to proving our main technical lemma, stated below.
\begin{restatable}{lemma}{mainlemma}\label{lem:local}
Let $X$ be a set of $m\ge2$ points in an axis-aligned square of side $\Delta>0$, and let $J\ge0$ be an integer. There is a graph $C$ on $X$ with $|E(C)|=O(m+(J+1)4^J)$ such that for every $p,q \in X$ with $|pq| \ge \Delta/16$ we have $d_C(p,q)\le |pq|+8\Delta(J+1)2^{-J}$.
\end{restatable}

Throughout this section, we assume that the given point set is rescaled to fit $[0,1]^2$. 
Given a walk $W=(z_0,\ldots,z_h)$, we use $\len(W)$ to define its length.

\subsection{Length of a walk}

We define several notions we use to bound the stretch.
\begin{definition}\label{def:intercept}
For a real number $s$, the \emph{intercept function of slope $s$} is $f_s(z)\coloneqq y(z)-s x(z)$.
Given a walk $W$, its \emph{intercept variation at slope $s$} is
$
 \var_s(W)\coloneqq \sum_{i=1}^h |f_s(z_i)-f_s(z_{i-1})|.
$
For points $p,q$ with $x(p)<x(q)$, their \emph{slope} is $\tau(p,q)\coloneqq \frac{y(q)-y(p)}{x(q)-x(p)}$.
\end{definition}

\begin{claim}\label{cl:one-step}
For any real $s$ and points $u,v$ with $x(u)\le x(v)$,
\begin{equation}\label{eq:one-step}
 |uv|\le \bigl(x(v)-x(u)\bigr)\sqrt{1+s^2}
              +|f_s(v)-f_s(u)|.
\end{equation}
\end{claim}
\begin{proof}
Put $a=x(v)-x(u)\ge0$ and $b=y(v)-y(u)$. The definition of intercept gives $f_s(v)-f_s(u)=b-sa$. The vector identity $(a,b)=(a,sa)+(0,b-sa)$ and the triangle inequality give
$
 |uv|=\|(a,b)\|_2\le\|(a,sa)\|_2+\|(0,b-sa)\|_2
       =a\sqrt{1+s^2}+|b-sa|.
$
\end{proof}

\begin{lemma}\label{lem:walk}
Let $W=(p=z_0,\ldots,z_h=q)$ be a horizontally nondecreasing walk with $x(p) < x(q)$. For its slope $\tau=\tau(p,q)$, one has $\len(W)\le |pq|+\var_\tau(W)$.
\end{lemma}
\begin{proof}
Apply Claim~\ref{cl:one-step} with $s=\tau$ to every step. The horizontal displacements telescope. Thus the definition of $\var$ gives
$
 \len(W)\le \bigl(x(q)-x(p)\bigr)\sqrt{1+\tau^2}+\var_\tau(W).
$
By the definition of a slope, the first term on the right-hand side is $|pq|$. This proves the lemma.
\end{proof}

\subsection{Spanner construction}

\begin{definition}\label{def:slope-tree}
The \emph{slope tree} has node set $\bigcup_{k=0}^J\N_k$, where $\N_k\coloneqq \{(k,t):t\in\{0,\ldots,2^k-1\}\}$.
The node $(0,0)$ is the root. A node $(k,t)$ with $k<J$ has two children: $(k+1,2t)$ and $(k+1,2t+1)$. The integer $k$ is its \emph{level}; nodes at level $J$ are leaves. To a node $v=(k,t)$ assign its \emph{slope interval} $I_v\coloneqq [-1+t2^{1-k},-1+(t+1)2^{1-k}]$  and \emph{lower-endpoint slope} $s_v\coloneqq -1+t2^{1-k}$.
\end{definition}

\begin{definition}\label{def:column}
Let $\delta=2^{-J}$ and $\ell_k\coloneqq 2^k\delta/64$, where $0 \le k \le J$.
For $a\in\mathbb Z$, the \emph{level-$k$ column} with index $a$ is
 $Q_{k,a}\coloneqq \{z\in\mathbb R^2:a\ell_k\le x(z)<(a+1)\ell_k\}$.
The value $c_k(z)\coloneqq \lfloor x(z)/\ell_k \rfloor$ is the \emph{level-$k$ column index} of $z$. A level-$J$ column is a \emph{final column}. 
\end{definition}
\begin{definition}\label{def:intercept-bin}
For $i\in\mathbb Z$, the \emph{intercept bin} with index $i$ is $B_i\coloneqq [i\delta,(i+1)\delta)$.

\end{definition}

\begin{claim}\label{cl:grid}
Every slope $\tau\in[-1,1]$ belongs to some final slope interval and to every slope interval on the ancestor path  of the corresponding leaf. Every level-$k$ column is contained in one final column. Moreover,
 $|I_v|=2^{1-k}$ for $v\in\N_k$, $
 \ell_J=1/64$, and $2^{1-k}\ell_k=\delta/32.$

\end{claim}
\begin{proof}
By definition, the interval $[-1,1]$  is covered by $2^k$ closed intervals at level $k$ with pairwise disjoint interiors. Furthermore, each child interval is contained in its parent interval. Consequently for every given $\tau$, there is a leaf interval containing it.
From the definition of $\ell_k$, we have $\ell_{k+1}=2\ell_k$. By definition of a column, we therefore have $
 Q_{k+1,a}=Q_{k,2a}\cup Q_{k,2a+1}$.
The three identities involving $I_v$ and $\ell_k$ follow directly from the  corresponding definitions.
\end{proof}

The construction is given in \Cref{alg:local}.  
The rest of this section is dedicated to analyzing the stretch and the number of edges of the construction. The stretch bound in \Cref{lem:local} is guaranteed by \Cref{lem:normalized-route} and the spanner size is guaranteed by \Cref{lem:normalized-size}. In the rest of this section, we analyze the construction for the original point set and bound the stretch between the pairs of points $p,q$ whose slope is in $[-1,1]$. The argument for the point set rotated by $\pi/2$ and the remaining pairs is analogous.

\begin{algorithm}[h]
  \caption{Local spanner construction. We perform the construction twice, once in the original coordinates and once after mapping \((x,y)\) to \((1-y,x)\), and take the union of the resulting edge sets.}\label{alg:local}
  \DontPrintSemicolon
  \KwIn{Point set $Y \subset [0,1]^2$, parameter $J$.}

  $E_\sur \coloneqq \emptyset$, \quad $E_\br \coloneqq \emptyset$\;

    Set $A_{(0,0)} \coloneqq Y$ \;

    \ForEach{slope-tree node $v=(k,t)$ in order of increasing $k$}{
      $S_v \coloneqq \emptyset$ \;
      Partition the incoming set $A_v$ into buckets
      \begin{equation*}
        U_v(a,i) \coloneqq
        \{z \in A_v : c_k(z)=a,\ f_{s_v}(z)\in B_i\}.
      \end{equation*}

      \ForEach{nonempty bucket $U_v(a,i)$}{
        Let $\ell$ and $r$ be its leftmost and rightmost points\;
        $S_v \gets S_v \cup \{\ell,r\}$\;
        Set $L_v(z)\coloneqq\ell$ and $R_v(z)\coloneqq r$
        for every $z\in U_v(a,i)$\;
      }

      \If{$k<J$}{
        For each child $w$ of $v$, set $A_w \coloneqq S_v$
      }

      Add to $E_\sur$ the survivor edges $\{z,L_v(z)\}, \{z,R_v(z)\}$ for $ (z\in A_v).$

      \If{$k=J$}{
        Add to $E_\br$ each bridge $\{a,b\}$ with $a,b\in S_v$ satisfying
        $
          c_J(a)<c_J(b),\qquad
          |f_{s_v}(b)-f_{s_v}(a)|\le 6(J+1)\delta.
        $
      }
    }
  
  \KwRet  $G \coloneqq \bigl(Y,E_\sur\cup E_\br\bigr)$
\end{algorithm}

\subsection{Spanner size}

\begin{definition}\label{def:counts}
An \emph{incoming occurrence} is a pair $(v,z)$ with $z\in A_v$, and a \emph{survivor occurrence} is a pair $(v,z)$ with $z\in S_v$. For level $k$, define
\begin{equation}\label{eq:level-counts}
 \mathcal A_k\coloneqq \sum_{v\in\N_k}|A_v|,\qquad
 \mathcal S_k\coloneqq \sum_{v\in\N_k}|S_v|,\qquad
 \mathcal B_k\coloneqq \sum_{v\in\N_k}\#\{(a,i):U_v(a,i)\ne\varnothing\}.
\end{equation}
These are the numbers of incoming occurrences, survivor occurrences, and nonempty buckets at that level, respectively.
\end{definition}

\begin{observation}\label{cl:bins}
For every closed real interval $[A,B]$ with $A\le B$, the number of intercept bins that intersect it is at most $(B-A)/\delta+2$.
\end{observation}

\begin{lemma}\label{lem:survivor-count}
For every $0\le k\le J$, $\mathcal B_k\le325\cdot 4^J$ and $\mathcal S_k\le650\cdot 4^J$.
\end{lemma}
\begin{proof}
The number of possible level-$k$ column indices is
$
 \left\lfloor\frac1{\ell_k}\right\rfloor+1
 =64\cdot 2^{J-k}+1\le65\cdot 2^{J-k}.
$

For every node $v$, by definition $-1\le s_v\le1$. Since $0\le x(z),y(z)\le1$, the definition of intercept implies $f_{s_v}(z)\in[-1,2]$. By \Cref{cl:bins}, the  bound on the number of possible bin indices is
$
 3/\delta+2=3\cdot2^J+2\le5\cdot2^J.
$
There are $2^k$ nodes at level $k$ by definition. Therefore, we have
$
 \mathcal B_k\le2^k\bigl(65\cdot 2^{J-k}\bigr)\bigl(5\cdot2^J\bigr)=325\cdot 4^J$. The algorithm retains at most two points from each nonempty bucket, so $\mathcal S_k\le2\mathcal B_k$. 
\end{proof}

\begin{claim}\label{cl:survivor-edge-count}
The number of survivor edges is $|E_\sur|=O(m+J4^J)$.
\end{claim}
\begin{proof}
The root receives the whole point set, thus $\mathcal{A}_0 = m$.
For $k<J$, each node has exactly two children, both receiving its survivor set. Consequently
$\mathcal A_{k+1}=2\mathcal S_k \le 1300\cdot 4^J.$
Each incoming occurrence contributes at most two survivor edges. Summing across all the levels proves the claim. 
\end{proof}

\begin{claim}\label{cl:bridge-count}
The number of bridges is $ |E_\br|=O((J+1)4^J)$.
\end{claim}
\begin{proof}
Fix a leaf $v$ and a leaf survivor $a\in S_v$. A point $b$ can be the other endpoint of a bridge from $a$ only if 
$f_{s_v}(b)\in[f_{s_v}(a)-6(J+1)\delta,\ f_{s_v}(a)+6(J+1)\delta]$. The length of this interval is  $12(J+1)\delta$. \Cref{cl:bins} bounds the number of bins intersecting this interval by $12(J+1)+2$. At most 65 final columns intersect the unit square. Thus the number of possible endpoints $b$ is at most
$2\cdot65\bigl(12(J+1)+2\bigr)\le1820(J+1).
$
There are $\mathcal S_J$ leaf survivor occurrences across all leaves. \Cref{lem:survivor-count} gives
$
 |E_\br|\le650\cdot 4^J\cdot1820(J+1)
 =1183000\,(J+1)4^J.
$
\end{proof}

\begin{lemma}\label{lem:normalized-size}
The normalized graph satisfies $|E(G)|
 =O\!\left(m+(J+1)4^J\right)$.
\end{lemma}
\begin{proof}
Recall that the construction is repeated twice, once for the original point set and once for the rotated point set. Thus, we multiply the bound by 2. \Cref{cl:survivor-edge-count,cl:bridge-count} give
$
 |E(G)|\le4m+5200J4^J+2366000\,(J+1)4^J.
$
\end{proof}

\subsection{Stretch}
\begin{claim}\label{cl:bucket-step}
Let $v\in\N_k$, let $p,q$ belong to the same bucket at $v$, and let $\tau\in I_v$. Then
\begin{equation}\label{eq:bucket-error}
 |f_\tau(q)-f_\tau(p)|\le\frac{33}{32}\delta\le2\delta.
\end{equation}
\end{claim}
\begin{proof}
The definition of columns, bins and a buckets give
$
 |x(q)-x(p)|\le\ell_k$, and $
 |f_{s_v}(q)-f_{s_v}(p)|\le\delta.
$
By the definition of $f_{\tau}(\cdot)$, we have
$
 f_\tau(q)-f_\tau(p)
 =f_{s_v}(q)-f_{s_v}(p)-(\tau-s_v)(x(q)-x(p)).
$
Putting everything together, the right-hand side can be upper bounded by $\delta+2^{1-k}\ell_k=33\delta/32$. 
\end{proof}

\begin{definition}\label{def:sequences}
Fix a leaf $v_J$, and its unique ancestor path $(v_0,\ldots,v_J)$, where $v_k\in\N_k$. For $p\in Y$, its \emph{right survivor sequence along this branch} is
\begin{equation}\label{eq:right-sequence}
 W^+(p;v_J)\coloneqq (z_{-1},z_0,\ldots,z_J),\qquad
 z_{-1}\coloneqq p,\quad z_k\coloneqq R_{v_k}(z_{k-1})\quad(0\le k\le J).
\end{equation}
Its \emph{left survivor sequence}, denoted $W^-(p;v_J)$, is defined by the same recursion with $L_{v_k}$ in place of $R_{v_k}$. Their final entries are the respective \emph{right leaf survivor} and \emph{left leaf survivor} of $p$ along this path.
\end{definition}

\begin{definition}\label{def:pair}
Given two distinct $p,q\in Y$ with $|x(p)-x(q)|\ge|y(p)-y(q)|$ and $x(p)<x(q)$, let $\tau(p,q)$ be their slope. 
Among the leaves whose slope intervals contain $\tau(p,q)$, choose the one with the smallest second index $t$, and call it the \emph{pair's leaf}. Its ancestor path is the \emph{pair's tree path}. 
%When $|x(p)-x(q)|<|y(p)-y(q)|$, we swap the coordinates and consider the construction rotated by $\pi/2$.
\end{definition}

\begin{claim}\label{cl:bridge}
For a pair $p,q$ with $x(p) < x(q)$, $|pq|\ge1/16$ and $|\tau(p,q)|\le 1$, let $v_J$ be its corresponding leaf, $a$ be the right survivor of $p$ and $b$ the left survivor of $q$. Then $ab$ is a bridge at $v_J$, and
\begin{equation}\label{eq:bridge-variation}
 |f_\tau(b)-f_\tau(a)|\le4(J+1)\delta.
\end{equation}
\end{claim}
\begin{proof}
We have $x(q)-x(p)\ge|pq|/\sqrt{2} > 1/64=\ell_J$. Thus $c_J(p)<c_J(q)$ implies
$
 c_J(a)=c_J(p)<c_J(q)=c_J(b).
$
By definition, we have $f_\tau(p)=f_\tau(q)$. By the triangle inequality, we obtain
$
 |f_\tau(b)-f_\tau(a)|
 \le |f_\tau(b)-f_\tau(q)|+|f_\tau(p)-f_\tau(a)|
 \le4(J+1)\delta,
$
proving \Cref{eq:bridge-variation}.
The final interval has width $2\delta$ by definition. The definition of the intercept and Equation~\eqref{eq:bridge-variation} give
\begin{align}
 |f_{s_{v_J}}(b)-f_{s_{v_J}}(a)|
 &\le |f_\tau(b)-f_\tau(a)|+|\tau-s_{v_J}|\,|x(b)-x(a)|\notag\\
 &\le4(J+1)\delta+2\delta
 \le6(J+1)\delta.\label{eq:bridge-exists}
\end{align}
In particular, there is a bridge between $a$ and $b$.
\end{proof}

\begin{lemma}\label{lem:normalized-route}
For every $p,q\in Y$ with $|pq|\ge1/16$, 
$
 d_G(p,q)\le |pq|+8(J+1)\delta.
$
\end{lemma}
\begin{proof}
Choose the orientation of \Cref{alg:local} in which $|x(q)-x(p)|\ge |y(q)-y(p)|$, and interchange $p$ and $q$, if necessary, so that $x(p)<x(q)$. In these coordinates, $\tau=\tau(p,q)\in[-1,1]$.
Let $v_J$ be the leaf corresponding to $p$ and $q$, let $a$ be the right survivor of $p$ and $b$ the left survivor of $q$ at $v_J$.
Concatenate $W^+(p;v_J)$, the edge $ab$ (which exists by \Cref{cl:bridge}), and $W^-(q;v_J)$ traversed in reverse. By definition the obtained walk $W$ is nondecreasing by $x$.

By \Cref{cl:bucket-step}, each of the two survivor sequences has intercept variation at most  $2(J+1)\delta$. \Cref{eq:bridge-variation} implies
$\var_\tau(W)\le2(J+1)\delta+4(J+1)\delta+2(J+1)\delta
 =8(J+1)\delta.
$
\Cref{lem:walk}  now yields
$
 d_G(p,q)\le\len(W)\le|pq|+8(J+1)\delta,
$
proving the lemma.
\end{proof}

\section{Spanner construction}\label{sec:constr}
In this section, we prove the following version of \Cref{lem:local}.
\begin{corollary}\label{cor:local-spanner}
Let $X$ be a set of $m\ge2$ points in an axis-aligned square of side $\Delta>0$. There is a geometric graph $C$ on $X$ with $\widetilde{O}(m)$ edges satisfying that every $p,q \in X$ with $|pq| \ge \Delta/16$, $d_C(p,q)\le |pq| + \widetilde{O}(\Delta/\sqrt{m})$.
\end{corollary}

\subsection{Auxiliary results}
Our construction relies on two standard techniques which we describe next.

\subsubsection{Shifting lemma}
We use the following well-known lemma due to Chan \cite{Cha98}.
\begin{lemma}[Lemma due to \cite{Cha98}; stated like Lemma 3.7 in \cite{CHJ20}]\label{lem:shifting}
Consider any two points \(p,q \in [0,1)^d\), and let
\(\mathcal{T}\) be the infinite quadtree of \([0,2)^d\).
For \(D = 2\lceil d/2\rceil\) and \(i = 0,\ldots,D\), let
\(v_i = (i/(D+1),\ldots,i/(D+1))\).
Then there exists an \(i \in \{0,\ldots,D\}\), such that
\(p+v_i\) and \(q+v_i\) are contained in a cell of \(\mathcal{T}\)
with side length \(\leq 2(D+1)\|p-q\|\).
\end{lemma}

In particular for $\mathbb{R}^2$, we need only 3 trees.
For a square $v$, we define its point set as $P_v=P\cap v$ and let $|P_v|$ denote the number of points in it. Let $\Delta_v$ be the side length of $v$. Let $\V$ be the collection of internal squares of all three trees. A square is indexed by its tree, so squares in different trees are distinct members of $\V$, even if they happen to coincide geometrically. All sums indexed by $v$, unless otherwise stated, range over $\V$.

\subsubsection{Heavy-light decomposition}
For each of the quadtrees, we use the heavy-light decomposition. 
For every internal square $v$, choose a child of maximum cardinality, breaking ties by a fixed rule, and denote it by $h(v)$. This is the \emph{heavy child}; every other child is a \emph{light child}. 
For an integer $k\ge0$, let $c_k(v)$ be the square reached by starting at $v$ and following heavy children for $k$ steps. Thus $c_0(v)=v$. If a singleton leaf is reached sooner, keep $c_k(v)$ at that leaf for all remaining steps. The sequence $v,c_1(v),c_2(v),\ldots$ is the \emph{heavy path from $v$}. 
For $x\in P_v$, let $b_k(v,x)$ be the square reached after $k$ steps along the unique path from $v$ to the leaf containing $x$. Again, stay at a reached leaf for any remaining steps. 
We use the following properties of the heavy-light decomposition.
\begin{observation}\label{lem:departure}
Let $k\ge1$ and $x\in P_v\setminus P_{c_k(v)}$. Then $|P_{b_k(v,x)}|\le |P_v|/2.$
\end{observation}

\begin{definition}\label{def:departure-collection}
For $x\in P$ and an integer $k\ge1$, define
$\D_k(x)\coloneqq\{v\in\V:x\in P_v\setminus P_{c_k(v)}\}.$
Its members are exactly those internal squares $v$ from which the path to $x$ departs from the heavy path within $k$ subdivisions. 
\end{definition}

\begin{lemma}\label{lem:count}
For every $x\in P$ and integer $k\ge1$,
$
 |\D_k(x)|\le3k\lfloor\log_2 n\rfloor.$
\end{lemma}
\begin{proof}
Fix one quadtree. All of its squares containing $x$ lie on a single root-to-leaf path. Partition the squares in $\D_k(x)$ in this tree into $k$ lists according to their depth modulo $k$, and order each list by increasing depth.
Successive squares in one list are at least $k$ levels apart. Let $N_0, N_1, \ldots,$ denote the cardinalities of the squares in one list. By  \Cref{lem:departure} we have that $N_j\le n2^{-j}$.
Observe that each square in $\D_k(x)$ has cardinality at least two. If a nonempty list has $r$ entries, then $2\le N_{r-1}\le n2^{-(r-1)}$, so $r\le\lfloor\log_2 n\rfloor$. 
The proof follows by summing over $k$ lists in each of the 3 trees. 
\end{proof}

\subsection{Construction}
\begin{definition}\label{def:sets} Let $L = \lceil \log_2(2n) \rceil$.
Assign each square a \emph{representative} $r_v\in P_v$, working upward from the leaves. A leaf uses its unique point and an internal square uses $r_v\coloneqq r_{h(v)}$. 
For every $v\in\V$, define
$
 N_v\coloneqq P_{c_L(v)}, R_v\coloneqq P_v\setminus N_v,$ and $
 t_v\coloneqq |R_v|.
$
\end{definition}

For every internal square \(v\in\mathcal V\), let \(S_v\) be the star centered at \(r_v\) and spanning \(P_v\). If \(t_v\geq2\), let \(C_v\) be the local graph obtained by applying \Cref{cor:local-spanner} to \(R_v\) in the square \(v\). Otherwise, let \(C_v\) be the edgeless graph on \(R_v\). The final graph is
\[
H=\left(P,\bigcup_{v\in\mathcal V}
\bigl(E(S_v)\cup E(C_v)\bigr)\right).
\]

\begin{lemma}\label{lem:remaining-counts}

 $\sum_{v \in \V} t_v =O(n\log^2{n}).$

\end{lemma}
\begin{proof}
Let $L = \lceil  \log_2(2n)\rceil $. By Definitions~\ref{def:departure-collection} and~\ref{def:sets},
$
 x\in R_v \Leftrightarrow v\in\D_L(x).
$
Hence, we have $\sum_v|R_v|=\sum_{x\in P}|\D_L(x)|$. Summing across all squares, we get
$
 \sum_v t_v=\sum_v|R_v|=\sum_{x\in P}|\D_L(x)|
 \le3nL\lfloor\log_2 n\rfloor.
$ The last inequality follows from \Cref{lem:count} with $k=L$.
\end{proof}

\subsection{Spanner size}\label{sec:global-size}
\begin{lemma}\label{lem:stars}
The union of all stars contains $\widetilde{O}(n)$ edges.
\end{lemma}
\begin{proof}
Consider one quadtree and add its stars from the leaves upward. At an internal square $v$, every edge from $r_v$ to a point in $N_v$ is already present in the heavy child's full star, because $r_v=r_{c_L(v)}$. Thus any new edge can be charged to an endpoint $x\in R_v$, meaning that every square adds at most $t_v$ new edges. Thus, the overall number of star edges is at most $\sum_{v \in \V} t_v = \widetilde{O}(n).$
\end{proof}

\begin{lemma}\label{lem:global-size}
The final graph has $\widetilde{O}(n)$ edges.
\end{lemma}
\begin{proof}
\Cref{lem:stars} bounds the edges contributed by stars by $\widetilde{O}(n)$. By \Cref{cor:local-spanner}, the number of edges added by \Cref{lem:local} at square $v$ is $\widetilde{O}(t_v)$. Summing over all squares we obtain the desired bound.

\end{proof}

\subsection{Stretch}\label{sec:global-stretch}

\begin{definition}
For each unordered pair $\{p,q\}\subseteq P$, fix a square \(v\in\mathcal V\) satisfying \(\{p,q\}\subseteq P_v\) and \(\Delta_v\leq16|pq|\). Such a square exists by \Cref{lem:shifting}. We call $v$ a \emph{serving square} for $\{p,q\}$.
The pair is \emph{star-served} if at least one endpoint belongs to $N_v$. Otherwise it is \emph{locally served}. Let $\Q_v$ be the set of locally served pairs whose serving square is $v$. Given distinct points $p,q \in X$ and a spanner $H$, we define their relative excess as $e_H(p,q) \coloneqq (d_H(p,q)-|pq|)/|pq|$.
\end{definition}

\begin{lemma}\label{lem:routes-star}
Every star-served pair has relative excess at most $32/n$. 
\end{lemma}
\begin{proof}
Let $v$ be the serving square of $\{p,q\}$. We have $|pq|\ge\Delta_v/16$.
Suppose without loss of generality that $p\in N_v$. The two star edges supply a walk through $r_v$ of length
$
 |pr_v|+|r_vq|\le |pq|+2|pr_v|\le |pq|+2\Delta_v/n.
$
The last inequality holds because the diameter of $N_v$ is at most $\Delta_v /n$. Dividing the excess length by $|pq|\ge\Delta_v/16$ gives the bound $32/n$.
\end{proof}

\begin{lemma}\label{lem:global-stretch}
The final graph satisfies $\avstr(H)\le1+\widetilde{O}(1/\sqrt{n})$.
\end{lemma}
\begin{proof}
By \Cref{lem:routes-star}, the total relative excess of star-served pairs is at most
$\binom n2\frac{32}{n}=O(n).$
The collections $\Q_v$ partition the locally served pairs.  By \Cref{cor:local-spanner}, the relative excess of every pair of points in $\Q_v$ is upper bounded by $\widetilde{O}(1/\sqrt{t_v})$, which gives
\begin{align}
 \sum_{v \in \V}
       \sum_{\{p,q\}\in\Q_v}e_H(p,q)
 \le\sum_{v \in \V}t_v^2\cdot \widetilde{O}(1/\sqrt{t_v})\notag
 &\le\widetilde{O}(\sqrt{n})\cdot \sum_{v \in \V}t_v =\widetilde{O}\!\left(n^{3/2}\right).\notag
\end{align}
Putting everything together, we obtain
$
 \avstr(H)\le1+\frac{32}{n}+\widetilde{O}(1/\sqrt{n})
 =1+\widetilde{O}(1/\sqrt{n})
$
\end{proof}

\section{Higher dimensions}\label{sec:highd}

We extend the planar construction of \Cref{sec:lem,sec:constr} to any fixed
\(d\ge 2\). Let \(P\) be a set of \(n\ge 2\) points in \(\mathbb R^d\).
Set \(r=d-1\), \(\alpha=1/(2r)\), \(s=2\lceil d/2\rceil+1\), and \(K=2s\).
Translate and uniformly scale \(P\) into \([0,1)^d\). By \Cref{lem:shifting},
there are \(s\) shifted quadtrees such that every pair of distinct points
\(p,q\in P\) lies in a cube \(v\) of side \(\Delta_v\le K|pq|\).
For the analysis, fix one such \emph{serving cube} for each pair.
The algorithm need not compute these assignments.

\paragraph*{Local graph.}
Let \(X\) be a set of \(m\ge 2\) points in an axis-aligned cube of side
\(\Delta>0\). We construct a graph \(C\) on \(X\) with
\(O_d(m\log^r(2m))\) edges such that
\[
  |pq|\ge \Delta/K
  \quad\Longrightarrow\quad
  d_C(p,q)\le |pq|+O_d\!\left(\Delta\,m^{-\alpha}\log(2m)\right).
\]
We first analyze the construction for an arbitrary integer depth \(J\ge 0\).
Normalize the cube to \([0,1]^d\) and set \(\delta=2^{-J}\).
Replace the two orientations in \Cref{alg:local} by \(d\) passes, one for
each choice of the longitudinal coordinate \(x\), and take the union of
their edges. In each pass write a point as \((x,y)\), where
\(y\in\mathbb R^r\), and define \(F_u(x,y)=y-ux\) for \(u\in[-1,1]^r\).

The root box \([-1,1]^r\) receives all of \(X\). Bisecting each coordinate
at every level \(k<J\) gives each box \(2^r\) closed children. At level
\(k\), a box has side \(2^{1-k}\). For a box with lower corner \(u\),
bucket incoming points by their column and intercept indices \(c_k(z),i_u(z)\), where
\[
  \ell_k=\frac{2^k\delta}{2K\sqrt d},\qquad
  c_k(z)=\left\lfloor\frac{x(z)}{\ell_k}\right\rfloor,\qquad
  i_u(z)=\left\lfloor\frac{F_u(z)}{\delta}\right\rfloor.
\]
Take the floor in \(i_u\) coordinatewise. In each nonempty bucket, keep
a leftmost and a rightmost point, breaking ties by a fixed rule. Join all
points in the bucket to both survivors, omitting loops, and pass the survivors
to every child. At a leaf, join its survivors \(a,b\) by a bridge whenever
\[
  c_J(a)<c_J(b)
  \qquad\text{and}\qquad
  \|F_u(b)-F_u(a)\|_\infty\le 6(J+1)\delta.
\]

\paragraph*{Local size.}
At level \(k\) there are \(2^{rk}\) boxes and \(O_d(2^{J-k})\) columns
per box. Since \(F_u(z)\in[-1,2]^r\), each column has \(O_d(2^{rJ})\)
possible intercept indices. Thus the number of buckets at this level is
\(O_d(2^{2rJ})\), as \(r\ge 1\), \(k\le J\), and
\[
  2^{rk}2^{J-k}2^{rJ}=2^{(r+1)J+(r-1)k}\le 2^{2rJ}.
\]
The root receives \(m\) points. Each nonleaf box sends at most two survivors
per bucket to each of its \(2^r\) children. Thus each subsequent level has
\(O_d(2^{2rJ})\) incoming occurrences, each contributing at most two edges. At a leaf,
there are \(O_d(1)\) columns and a bridge window meets \(O(J+1)\) bins per intercept
coordinate, as in \Cref{cl:bridge-count}. With at most two survivors per
bucket, each leaf survivor has \(O_d((J+1)^r)\) possible bridge endpoints.
Summing over all passes and using \(r\ge 1\) gives
\[
  |E(C)|=O_d\!\left(m+(J+1)^r 2^{2rJ}\right).
\]

\paragraph*{Local stretch.}
Consider a pair at normalized distance at least \(1/K\). Choose a coordinate
\(x\) of largest absolute displacement and order the pair so that
\(x(p)<x(q)\). Then
\[
  \tau=\frac{y(q)-y(p)}{x(q)-x(p)}\in[-1,1]^r,\qquad
  x(q)-x(p)\ge \frac{|pq|}{\sqrt d}\ge \frac{1}{K\sqrt d}=2\ell_J.
\]
Choose any leaf containing \(\tau\). Along the path from the root to this
leaf, follow rightmost survivors from \(p\) and leftmost survivors from
\(q\), staying put whenever the chosen survivor is the current point.
Let \(a,b\) be the respective leaf survivors. Since \(\ell_{k+1}=2\ell_k\),
each column lies in a single final column. Every survivor step stays in
its column, so \(c_J(a)=c_J(p)<c_J(q)=c_J(b)\).

For a step \(z,z'\) at level \(k\) with box corner \(u\), the bucket
definition and \(\|\tau-u\|_\infty\le 2^{1-k}\) give, as in
\Cref{cl:bucket-step},
\[
  \|F_\tau(z')-F_\tau(z)\|_\infty
  \le \|F_u(z')-F_u(z)\|_\infty
      +\|\tau-u\|_\infty |x(z')-x(z)|
  \le \delta+2^{1-k}\ell_k\le 2\delta.
\]
Each chain uses at most \(J+1\) edges. Since \(F_\tau(p)=F_\tau(q)\), we obtain
\[
  \|F_\tau(b)-F_\tau(a)\|_\infty
  \le \|F_\tau(b)-F_\tau(q)\|_\infty
      +\|F_\tau(p)-F_\tau(a)\|_\infty
  \le 4(J+1)\delta.
\]
For the leaf corner \(u\), we have \(\|\tau-u\|_\infty\le 2\delta\)
and \(|x(b)-x(a)|\le 1\). Hence, as in \Cref{cl:bridge},
\(\|F_u(b)-F_u(a)\|_\infty\le 4(J+1)\delta+2\delta\le 6(J+1)\delta\),
so \(ab\) is a bridge.

Following the first chain, the bridge, and the second chain in reverse
gives an \(x\)-monotone walk \(W\) from \(p\) to \(q\). The two chains
and the bridge together satisfy
\[
  \sum_{zz'\in W}\|F_\tau(z')-F_\tau(z)\|_\infty
  \le (2+4+2)(J+1)\delta=8(J+1)\delta,
\]
where steps are counted with multiplicity. As in \Cref{lem:walk},
write each step as \(h(1,\tau)+(0,F_\tau(z')-F_\tau(z))\), where
\(h=x(z')-x(z)\ge 0\). The first terms have total length
\((x(q)-x(p))\|(1,\tau)\|_2=|pq|\).
Using \(\|w\|_2\le\sqrt r\,\|w\|_\infty\) in \(\mathbb R^r\)
and rescaling gives
\[
  d_C(p,q)\le |pq|+8\sqrt r\,\Delta(J+1)2^{-J}
  \qquad\text{whenever } |pq|\ge\Delta/K.
\]
Taking \(J=\lceil\alpha\log_2 m\rceil\) gives \(2^{2rJ}\le 2^{2r}m\)
and \(2^{-J}\le m^{-\alpha}\), proving both local bounds.

\paragraph*{Global graph.}
Use the stars and representatives of \Cref{sec:constr} in all \(s\) trees.
Set \(L=\lceil\log_2(2n)\rceil\). For each internal cube \(v\), put
\(N_v=P_{c_L(v)}\), \(R_v=P_v\setminus N_v\), and \(t_v=|R_v|\).
Include all stars in \(H\). For each \(v\) with \(t_v\ge 2\), add the local
graph on \(R_v\) constructed in \(v\).

In each tree the path to a point takes at most \(\lfloor\log_2 n\rfloor\)
light edges, since a light child contains at most half its parent's points.
A point belongs to \(R_v\) exactly when its path from \(v\) takes a light
edge within the first \(L\) steps. Each light edge accounts for at most
\(L\) such ancestors, so
\[
  \sum_v t_v\le snL\lfloor\log_2 n\rfloor=O_d(n\log^2(2n)).
\]
When stars are added from the leaves upward, the heavy child's star
already contains every edge from \(r_v\) to another point of \(N_v\).
Thus the star at \(v\) adds at most \(t_v\) new edges. Including the
local graphs gives
\[
  |E(H)|=O_d\!\left(\log^r(2n)\sum_v t_v\right)
        =O_d\!\left(n\log^{d+1}(2n)\right).
\]

\paragraph*{Average stretch.}
Fix a pair \(p,q\) with serving cube \(v\). The set \(N_v\) lies in a cube
of side \(2^{-L}\Delta_v\) or is a singleton if the heavy path ends early.
If \(p\in N_v\), then \(|pr_v|\le\sqrt d\,2^{-L}\Delta_v\) since
\(r_v\in N_v\). Routing through \(r_v\) gives
\[
  e_H(p,q)\le \frac{2|pr_v|}{|pq|}
  \le 2K\sqrt d\,2^{-L}\le \frac{K\sqrt d}{n}.
\]
If \(q\in N_v\), the same bound follows by symmetry. If neither endpoint
lies in \(N_v\), both lie in \(R_v\). Since \(|pq|\ge\Delta_v/K\), the
local bound gives \(e_H(p,q)=O_d(t_v^{-\alpha}\log(2n))\). At most
\(t_v^2\) such pairs are assigned to \(v\).
Averaging over all unordered pairs and using
\(t_v^{2-\alpha}\le n^{1-\alpha}t_v\), we conclude that
\[
  \avstr(H)-1
  =O_d\!\left(\frac1n+
       \frac{\log(2n)}{\binom n2}\sum_{v:\,t_v\ge 2}t_v^{2-\alpha}\right)
  =O_d\!\left(n^{-\alpha}\log^3(2n)\right).
\]

\section{Lower bound}\label{sec:lb}

This section is dedicated to the proof of \Cref{thm:lb}. The instance and the argument are a natural generalization of the lower bound from \cite{DMS15}.

\lb*

\begin{proof}
Let $r = d-1$. Suppose for simplicity that $n = 2k^{r}$ for some integer $k$.\footnote{For arbitrary $n$, take $k=\lceil(n/2)^{1/r}\rceil$ and retain $\lfloor n/2\rfloor$ and $\lceil n/2\rceil$ grid points, respectively. If $n$ is odd, at most $\lfloor n^2/8\rfloor=(n^2-1)/8$ crossing pairs are covered, still at most half.} The instance consists of two $(d-1)$-dimensional grids, $G_0$ with $x$-coordinate 0 and $G_1$ with $x$-coordinate 1. By scaling coordinates by $h = 1/(k\sqrt{r})$, the diameter of both grids is at most 1. The distance between a pair $p \in G_0$ and $q \in G_1$ is between $1$ and $\sqrt{2}$ by construction.

Let $H$ be an arbitrary spanner with $m=o(n^2)$ edges, and let $B$ be the number of edges of $H$ joining $G_0$ and $G_1$. Since $B\le m=o(n^2)$, we have $B\le n^2/8$ for sufficiently large $n$, so that $T\ge1$ in the definition below. Let
\begin{align*}
T = \left(\frac{n^2}{8B}\right)^{1/(2r)}, \qquad \rho = hT/4.
\end{align*}
A crossing edge has endpoints $a \in G_0$ and $b \in G_1$. It covers $(p,q) \in G_0 \times G_1$ if $|pa| \le \rho$ and $|qb| \le \rho$. Observe that a ball of radius $\rho$ contains at most $T^r$ vertices. Hence, the number of covered pairs is at most $BT^{2r} = \frac{n^2}{8}$. In other words, at least half of the pairs $(a,b) \in G_0 \times G_1$ are uncovered. 

We next claim that an uncovered pair makes a detour of $\Omega(\rho)$.
Fix an uncovered pair \((p,q)\in G_0\times G_1\). Every \(p\)-to-\(q\) path uses a crossing edge \(ab\), and either \(|pa|>\rho\) or \(|qb|>\rho\). By symmetry, assume \(|pa|>\rho\). For any \(v\in G_0\), its distance to \(q\) is \(f(t)=\sqrt{1+t^2}\), where \(t\le1\) is their distance in the last \(d-1\) coordinates. Moving from \(p\) to \(a\) changes \(t\) by at most \(|pa|\). Since \(f'(t)\le1/\sqrt2\) on \([0,1]\), we get \(|aq|\ge |pq|-|pa|/\sqrt2\). The path visits \(a\), so its length exceeds \(|pq|\) by at least
\[
|pa|+|aq|-|pq|\ge (1-1/\sqrt2)|pa|=\Omega(\rho).
\]
Since \(|pq|\le\sqrt2\), the relative excess is also \(\Omega(\rho)\).

Since $k=\Theta(n^{1/r})$ and $B\le m$, we have
\begin{align*}
\rho
&= \frac{1}{4k\sqrt{r}}
   \left(\frac{n^2}{8B}\right)^{1/(2r)}
 = \Theta_d(B^{-1/(2r)})
 = \Omega_d(m^{-1/(2r)}).
\end{align*}
Since a constant fraction of all unordered pairs are uncovered,
the average stretch of $H$ is at least
$1+\Omega_d(m^{-1/(2r)})$, as claimed.

\end{proof}
\section{Extending the edge budget}\label{sec:budget}

In this section, we extend the construction of \Cref{sec:highd}  to every integer $n\le m\le \binom{n}{2}$, obtaining a spanner with $\widetilde{O}(m)$ edges and average stretch
$1+\widetilde{O}(m^{-1/(2d-2)})$.

Put $r=d-1$, $\alpha=1/(2r)$, and $\lambda=m/n$.
Use the shifted quadtrees, stars, and residual sets $R_v$ of
\Cref{sec:highd}. We modify only the depth
of the local slope trees. 
For every cube $v$ with $t_v=|R_v|\geq2$, set
$B_v=\lambda t_v$ and construct the local graph on $R_v$
with slope-tree depth $J_v=\lceil\alpha\log_2 B_v\rceil$.
Skip the local graph when $t_v<2$.

Indeed, at arbitrary depth $J$, the count in \Cref{sec:highd} gives
$O_d(2^{2rJ})$ buckets per level. Each bucket passes $O_d(1)$ survivors
to its children, and each leaf survivor has $O_d((J+1)^r)$ possible
bridge endpoints. Including the $O_d(t_v)$ edges at the roots of the
slope trees, the local graph has
\[
  O_d\!\left(t_v+(J+1)^r2^{2rJ}\right)
\]
edges. The route in the same section has additive excess
$O_d(\Delta_v(J+1)2^{-J})$. Since $B_v\le n^2$, at depth $J_v$ the
edge bound is $O_d(B_v\log^r(2n))$, and division by the distance
of a pair served at $v$, which is $\Omega_d(\Delta_v)$, gives
relative excess $O_d(B_v^{-\alpha}\log(2n))$ for each locally served pair.

By \Cref{lem:remaining-counts} and its $d$-dimensional version,
$\sum_v t_v=O_d(n\log^2(2n))$. Thus all local graphs together use
$O_d(\lambda n\log^{r+2}(2n))$ edges, which also absorbs the stars.
At most $t_v^2$ pairs are locally served at $v$, so their total relative
excess, summed over all cubes, is at most
\[
  O_d\!\left(\lambda^{-\alpha}\log(2n)
    \sum_{v:\,t_v\ge2} t_v^{2-\alpha}\right)
  \le O_d\!\left(\lambda^{-\alpha} n^{1-\alpha}\log(2n)
    \sum_v t_v\right).
\]
Dividing by $\binom n2$ gives $O_d((\lambda n)^{-\alpha}\log^3(2n))$.
Star-served pairs have relative excess $O_d(1/n)$, which is at most
$O_d(m^{-\alpha})$ since $m\le n^2$ and $2\alpha\le1$.
Finally, $\lambda n=\Theta(m)$ and $r+2=d+1$.

\section{Construction time}\label{sec:time}

For fixed $d\geq 2$, we construct the spanner of \Cref{thm:main}
in $O_d(m\log^{d+1}(2n))$ time, taking $m=n$ for the basic
construction.

\paragraph*{Stars and residual sets.}
We assume unit-cost coordinate arithmetic, floor, and operations for
finding the lowest common ancestor of two points in a dyadic quadtree.
In this model, we build the shifted compressed quadtrees in
$O_d(n\log n)$ time, storing the original cell depths.
A single linear-time DFS computes the subtree sizes, heavy children,
representatives, and leaf intervals of each compressed quadtree.

At each branching cell $b$, scan the leaf intervals of its light children.
For each point $x$ encountered, emit $\{r_b,x\}$. This generates the
union of all stars. Indeed, for any star edge $\{r_v,x\}$, the path
from $v$ to $x\ne r_v$ first takes a light edge at some branching
cell $b$ with $r_b=r_v$.

At the same visit to $x$, record $(v,x)$ for $v=b$ and for each of
the first $L-1$ ancestors of $b$, stopping at the root, where
$L=\lceil\log_2(2n)\rceil$. Count ordinary dyadic levels, including
unary cells inside compressed edges. Identify each such implicit cell
by its compressed edge and its original depth. These records give
exactly the memberships $x\in R_v$, since the path from $v$ to $x$
takes a light edge within its first $L$ steps precisely when
$x\notin P_{c_L(v)}$. Each point takes at most $\log_2 n$ light
edges per tree, so the scan produces $O_d(n\log^2(2n))$ records,
independently of the spread. Sorting by cell and point and discarding
duplicate records yields all nonempty $R_v$ in $O_d(n\log^3(2n))$ time.

\paragraph*{Local graphs.}
Write $r=d-1$. Consider a cell $v$ with $t_v=|R_v|\geq 2$ and
slope-tree depth $J=J_v$. At each slope box, index an array by column
and intercept-bin indices. Two passes over the incoming points suffice
to find the two prescribed survivors in each occupied bucket and emit
the survivor edges. Pass each distinct survivor to each child.
At a leaf, for every survivor and every later column, inspect the bins
intersecting its bridge window and apply the bridge test to their
survivors. There are $O_d(1)$ later columns and $O_d((J+1)^r)$ bins
per window in each column, each with at most two survivors.

The bucket count of \Cref{sec:highd} bounds the number of array slots
across each level by $O_d(2^{2rJ})$, and each occupied bucket sends
$O_d(1)$ points to the next level. Thus, including array initialization
and repeated edge occurrences, the local computation takes
\[
  O_d\!\left(t_v+(J+1)^r 2^{2rJ}\right)
\]
time. After processing all cells, discard loops and order the endpoints
of each emitted edge by label. Two stable counting-sort passes on the
endpoint labels $1,\ldots,n$, followed by a linear scan, remove duplicate
edges in time linear in $n$ plus the number of emitted edges.

\paragraph*{Total time.}
Put $\lambda=m/n$. For both the basic construction and the extension
in \Cref{sec:budget}, we have $2^{2rJ_v}=O_d(\lambda t_v)$ and
$J_v=O_d(\log(2n))$ whenever $t_v\geq 2$.
By \Cref{lem:remaining-counts} and its $d$-dimensional generalization
in \Cref{sec:highd}, we have $\sum_v t_v=O_d(n\log^2(2n))$.
The total construction time is therefore
\begin{align*}
 &O_d\!\left(n\log^3(2n)+
       \lambda\log^r(2n)\sum_v t_v\right)\\
 &\qquad=O_d\!\left(n\log^3(2n)+m\log^{r+2}(2n)\right)\\
 &\qquad=O_d\!\left(m\log^{d+1}(2n)\right),
\end{align*}
since $m\geq n$ and $r+2=d+1\geq 3$.
This completes the proof of \Cref{thm:main}.
\section{Lightness lower bound}\label{sec:light}

In this section, we prove a lightness lower bound summarized in the following theorem.

\begin{theorem}
For every $n\ge 2$ there is a planar $n$-point set $P$ such that, for every
$\eps>0$, any spanner $H$ on $P$ with $\avstr(H)\le 1+\eps$ has lightness
$\Omega\bigl(\min\{n^2,\eps^{-2}\}\bigr)$.
\end{theorem}
\begin{proof}
Put $k=\lfloor n/2\rfloor$ points on the line $x=0$ and $\ell=n-k$
points on $x=1$. On each line start at height zero and space consecutive
points $1/n$ apart. The consecutive edges on the two lines and the unit
edge joining their bottom endpoints form a spanning tree of weight less
than $2$. It therefore suffices to count edges crossing between the lines,
each of which has length at least $1$.

Call a crossing pair $(p,q)$ good if its stretch is at most $1+4\eps$.
The sum of the relative excesses over all pairs is at most
$\eps\binom n2$. Hence at most $\binom n2/4\le k\ell/2$ crossing pairs
are not good. For each good pair, take the first crossing edge $ab$ on a
shortest $p$-to-$q$ path, with $p,a$ on the left line. Write $y_v$ for the
height of $v$.  We have
\[
 d_H(p,q)\ge |pa|+|ab|+|bq|
 \ge |pq|+(1-1/\sqrt{2})(|pa|+|bq|).
\]
Since $|pq|\le\sqrt{2}$, goodness implies that both $|pa|$ and $|bq|$ are
at most $C\eps$, where $C=4\sqrt{2}/(1-1/\sqrt{2})$. The spacing on
each line thus allows at most $(1+2Cn\eps)^2$ good pairs to use any fixed
crossing edge as their first. The number of crossing edges is at least
\[
 \frac{k\ell}{2(1+2Cn\eps)^2}
 =\Omega\!\left(\frac{n^2}{(1+n\eps)^2}\right)
 =\Omega\bigl(\min\{n^2,\eps^{-2}\}\bigr).
\]
Dividing their total length by the spanning-tree bound proves the claim.
\end{proof}

\section{AI disclosure}
We developed the basic construction in \Cref{sec:basic} without any AI assistance.
Although elementary, this construction provided the starting point from which
ChatGPT 5.6 Sol developed the full argument presented in \Cref{sec:lem,sec:constr}.
We wrote the entire manuscript on our own and used ChatGPT 6.3 Astra for editorial assistance
on the final draft. We take full responsibility for the contents of the paper,
including the correctness of all proofs.

\bibliographystyle{alpha}
\bibliography{ref}
\end{document}